\documentclass[aps,pra,twocolumn,showpacs,showkeys,superscriptaddress,reprint]{revtex4-1}
\usepackage{graphics}
\usepackage{graphicx}
\usepackage{amsmath,amssymb,amsfonts}
\usepackage{amsthm}
\usepackage{mathrsfs}
\usepackage{xcolor}
\usepackage{textcomp}
\usepackage{booktabs}
\usepackage{bm}
\usepackage{physics}
\usepackage{mathtools}
\usepackage{hyperref}

\begin{document}

\title{Cavity-Induced Enhancement of Singlet Pairing in a One-Dimensional Extended Hubbard Model}

\author{Haoyuan Shi}
\affiliation{Department of Mechanical Engineering and Materials Science, University of Pittsburgh, Pittsburgh, PA 15261, USA}

\author{Henry Margasak}
\affiliation{Department of Mechanical Engineering and Materials Science, University of Pittsburgh, Pittsburgh, PA 15261, USA}

\author{Juan José Mendoza-Arenas}
\email{jum151@pitt.edu}
\affiliation{Department of Mechanical Engineering and Materials Science, University of Pittsburgh, Pittsburgh, PA 15261, USA}
\affiliation{Department of Physics and Astronomy, University of Pittsburgh, Pittsburgh, PA 15261, USA}

\begin{abstract}
Embedding quantum matter in optical cavities enables the manipulation of ordered phases in correlated electron systems by quantum fluctuations of light. However, the extent to which electron--photon coupling modifies superconducting correlations in such systems, and the nature of the mechanism that governs this modification, remain open questions. Here, we use matrix product states to simulate the ground state of a half-filled one-dimensional extended Hubbard model in its singlet superconducting phase, coupled to a single-mode cavity. We show that electron--photon coupling enhances singlet pairing correlations, as reflected in an increase of the charge Luttinger parameter, with an enhancement that grows with the coupling and the cavity frequency. The Luttinger-liquid description no longer holds beyond a critical coupling that increases with the cavity frequency. An analytical treatment reveals the mechanism underlying the enhancement of pairing correlations: a cavity-induced renormalization of the electron hopping, which accounts for its dependence on both the coupling strength and the cavity frequency. Our results provide theoretical insights for developing novel strategies to control the electronic properties of quantum materials.
\end{abstract}

\maketitle

\section*{Introduction}
Embedding quantum materials into an optical cavity offers a promising route to manipulate strongly correlated states of matter, giving rise to the field of cavity quantum materials~\cite{frank2022apr, lu2025advopt}. The cavity field is confined within a small optical mode volume, which greatly enhances the light--matter interaction strength compared to free space. Recent studies have demonstrated that coupling quantum materials to cavity fields can influence a broad range of phenomena. Theoretical studies have predicted the manipulation of magnetic order~\cite{vinasbostrom2024npj, wang2026arxiv, yarmohammadi2026prl}, superradiant phase transitions~\cite{sur2026natcom}, and topological phases~\cite{mendez2020prr, dmytruk2022comm, mendezcordoba2023prb, becerra2026prb, ritzzwilling2026arxiv, bacciconi2024prb}. Experimentally, cavity-induced modifications have been reported in scenarios such as quantum Hall systems~\cite{appugliese2022sci, enkner2024arxiv} and metal-to-insulator transitions~\cite{jarc2023nat}. Within the field of cavity quantum materials, control of superconductivity has attracted particular attention. Theoretical studies have predicted cavity-modified pairing and superconducting phases~\cite{frank2019prl, li2020prl, yang2026arxiv, kozin2025prb}. While initial experiments showed cavity-suppressed superconductivity~\cite{keren2026nature}, more recent studies have indicated cavity-enhanced superconducting properties. The latter include an enhanced transition temperature in NbSe$_2$~\cite{zhang2026cavity, wang2026nature} and an increased superconducting response in an underdoped cuprate~\cite{montanaro2026cavity}. These seminal advances raise the question of to what extent the light--matter coupling modifies superconducting correlations in interacting electron systems.

A powerful strategy to unravel the mechanisms of state control in quantum materials is to analyze  simple yet rich models that capture their essential physics. A prominent example is the extended Hubbard model (EHM), which incorporates electron hopping, on-site Coulomb interaction, and nearest-neighbor interaction. Many solid-state systems can be effectively described by the one-dimensional (1D) EHM~\cite{iemini2015prb, chen2021, padma2025prx, scheie2025arxiv, singla2015prl}, which exhibits a diverse phase diagram. Using this generic model as a platform to unveil key universal physics emerging in cavity quantum materials is thus a natural step forward.

Various works have investigated the physics of half-filled 1D Hubbard-type chains coupled to a cavity~\cite{sentef2020prr, nakamoto2025prb, passetti2023prl}. Regarding superconductivity, it has been argued that vacuum fluctuations in cavity-coupled Hubbard models enhance the charge-density-wave (CDW) correlations and suppress the singlet superconducting (SS) correlations~\cite{li2020prl}. However, no enhancement of pairing correlations due to vacuum fluctuations has been reported in interacting electron systems. Here we demonstrate that a substantial enhancement of singlet pairing exists, and that it can be finely tuned by modifying the light--matter coupling strength and the cavity frequency.

In particular, we investigate the ground-state properties of the half-filled 1D EHM in the SS phase, coupled to a single-mode cavity. We simulate the ground state of the full light--matter Hamiltonian using the density matrix renormalization group (DMRG) method and determine the spatial decay of SS correlations over a range of coupling strengths $g$ and cavity frequencies $\omega$. We demonstrate that cavity coupling enhances the SS correlations, characterized by the charge Luttinger parameter $K_\rho$. This parameter grows with $g$, and the enhancement weakens at lower cavity frequencies. Beyond a critical coupling $g_c$, which increases with $\omega$, the Luttinger-liquid description no longer holds. We obtain an effective Hamiltonian via a Schrieffer--Wolff (SW) transformation and derive an expression for $K_\rho$ by combining it with Luttinger-liquid theory, $g$-ology, and renormalization group (RG) analysis. This analytical framework identifies the underlying microscopic mechanism as a renormalization of the electron hopping amplitude.

\section*{Results}

\begin{figure}[t]
\begin{center}

\begin{minipage}{\columnwidth}
\hspace*{-0.07\columnwidth}%
\begin{minipage}[c]{0.035\columnwidth}
\centering
\raisebox{0.5cm}[0pt][0pt]{\textbf{(a)}}
\end{minipage}%
\begin{minipage}[c]{0.55\columnwidth}
\centering
\includegraphics[width=0.95\linewidth, trim={28pt 0pt 32pt 0pt}]{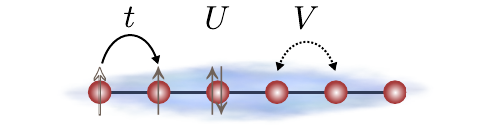}
\end{minipage}%
\begin{minipage}[c]{0.05\columnwidth}
\centering
\raisebox{0.5cm}[0pt][0pt]{\textbf{(c)}}
\end{minipage}%
\begin{minipage}[c]{0.35\columnwidth}
\centering
\includegraphics[width=1.0\linewidth]{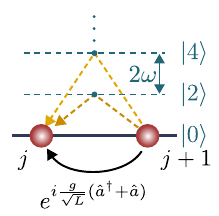}
\end{minipage}
\end{minipage}


\begin{minipage}{\columnwidth}
\hspace*{-0.07\columnwidth}%
\begin{minipage}[c]{0.035\columnwidth}
\centering
\raisebox{1.1cm}[0pt][0pt]{\textbf{(b)}}
\end{minipage}%
\begin{minipage}[c]{0.55\columnwidth}
\centering
\includegraphics[
    width=0.95\linewidth,
    trim={70pt 0pt 70pt 0pt},
    clip
]{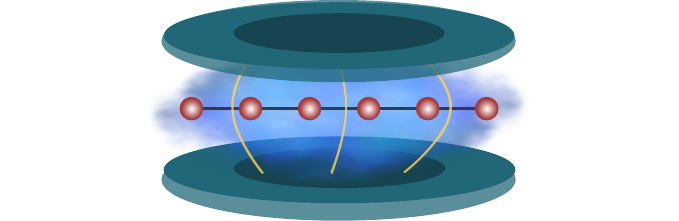}
\end{minipage}%
\begin{minipage}[c]{0.05\columnwidth}
\centering
\raisebox{1.1cm}[0pt][0pt]{\textbf{(d)}}
\end{minipage}%
\begin{minipage}[c]{0.35\columnwidth}
\centering
\raisebox{-0.3cm}[\height][\depth]{\includegraphics[width=1.15\linewidth]{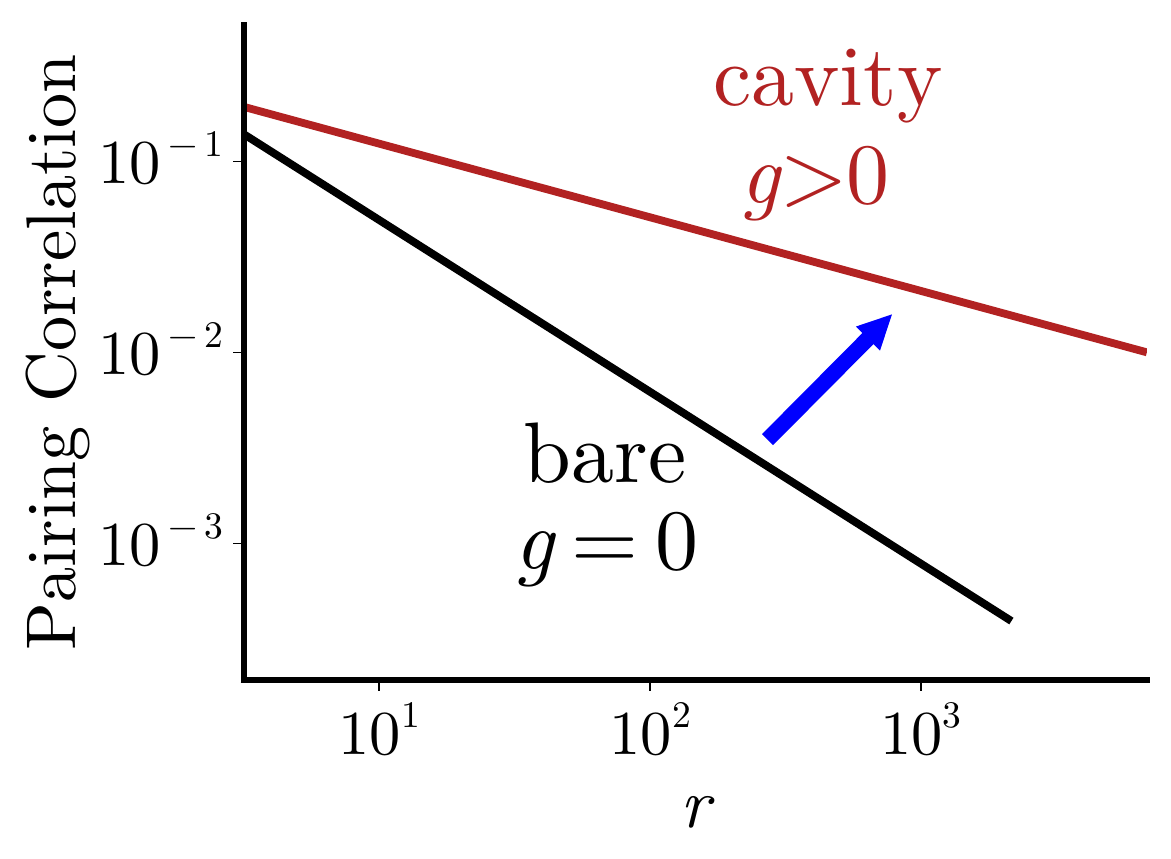}}
\end{minipage}%
\end{minipage}

\end{center}

\caption{\textbf{Model setup.}
(a) Schematic illustration of the 1D EHM.
(b) The extended Hubbard lattice is coupled to a single-mode cavity. The cavity mode propagates transversely to the chain, as represented by the yellow lines. The size and color saturation of the blue regions indicate the pairing correlation strength.
(c) Electron hopping dressed by the Peierls phase; dashed arrows indicate hopping processes assisted by an even number of virtual photons (see Eq.~\eqref{eq:DKJ}).
(d) Schematic illustration of the cavity-induced enhancement of superconducting pairing correlations.}

\label{fig:system}
\end{figure}

\hspace{-0.35cm}\textbf{Model.}
We consider a 1D EHM coupled to a single-mode cavity, as illustrated in Figs.~\ref{fig:system}(a) and \ref{fig:system}(b). The system is described by the Hamiltonian
\begin{align}\label{eq:hamiltonian}
\hat H = & -t \sum_{j,\sigma} \left(
e^{i \frac{g}{\sqrt{L}}(\hat a^\dagger + \hat a)} \hat c^\dagger_{j\sigma} \hat c_{j+1,\sigma} + \mathrm{h.c.}
\right) \nonumber \\
& + U \sum_j \hat n_{j\uparrow} \hat n_{j\downarrow}
+ V \sum_j \hat n_j \hat n_{j+1}
+ \omega \hat a^\dagger \hat a ,
\end{align}
where $t$ is the hopping amplitude, and $U$ and $V$ denote the on-site and nearest-neighbor electron interactions, respectively. Here, $\hat{c}^\dagger_{j\sigma}$ ($\hat{c}_{j\sigma}$) is the fermionic creation (annihilation) operator at site $j$ with spin $\sigma$, $\hat{n}_{j\sigma} = \hat{c}^\dagger_{j\sigma} \hat{c}_{j\sigma}$ is the corresponding number operator, and $\hat{n}_j = \sum_\sigma \hat{n}_{j\sigma}$ is the total number operator at site $j$. The coupling to the cavity field is introduced via a Peierls phase proportional to $(\hat a^\dagger + \hat a)$, as illustrated in Fig.~\ref{fig:system}(c), where $\hat a^\dagger$ and $\hat a$ are the photon creation and annihilation operators, $g$ is the light--matter coupling strength, and $\omega$ is the cavity frequency~\cite{li2020prb, sentef2020prr, passetti2023prl, nakamoto2025prb, eckhardt2022comm}. The normalization $1/\sqrt{L}$ ensures that the coupling vanishes in the thermodynamic limit, restoring the bare EHM. To investigate the impact of quantum light on the SS state, we set $t = 1$ as the energy unit and focus on the half-filled system with $U = -2.0$ and $V = -0.3$. For these interaction parameters, the ground state of the EHM lies within the SS phase~\cite{tsuchiizu2002prl, tsuchiizu2004prb, nakamura1999jpsj}.

To characterize the superconducting order, we compute the SS pairing correlation function
\begin{align}\label{eq:Css}
C_{\mathrm{SS}}(r) = &\frac{1}{4} \Big(
\langle \hat \Delta_{i}^\dagger \hat \Delta_{i+r} \rangle + \langle \hat \Delta_{i+1}^\dagger \hat \Delta_{i+r} \rangle \nonumber \\
&+ \langle \hat \Delta_{i}^\dagger \hat \Delta_{i+r+1} \rangle + \langle \hat \Delta_{i+1}^\dagger \hat \Delta_{i+r+1} \rangle \Big),
\end{align}
where $\hat \Delta_i^\dagger = \hat c^\dagger_{i\uparrow} \hat c^\dagger_{i\downarrow}$ is the on-site electron-pair creation operator. The four-term average in Eq.~\eqref{eq:Css} is derived from the continuum (bosonized) description of the Luttinger liquid~\cite{Giamarchi}; see Supplementary Information, Sec.~V~B, for details. In the Luttinger-liquid framework, $C_{\mathrm{SS}}(r)$ decays as a power law with distance $r$~\cite{Giamarchi, voit1995rpp, miranda2003bjp}. Under periodic boundary conditions, the finite chain forms a ring. Consequently, the bare distance $r$ is replaced by the conformal distance $d(r|L)$, given by
\begin{equation}\label{eq:conformal_distance}
d(r|L) = \frac{L}{\pi}\sin\!\left(\frac{\pi r}{L}\right).
\end{equation}
This substitution is also commonly adopted in analyses of entanglement and correlations in finite periodic systems~\cite{cazalilla2004jpb, calabrese2011prl, calabrese2004jstat, patil2017prb}. In the thermodynamic limit $L \to \infty$, $d(r|L)$ recovers the bare distance $r$.
\begin{figure}[t]
\centering
\includegraphics[width=1.0\columnwidth, trim=0 10 0 0, clip]{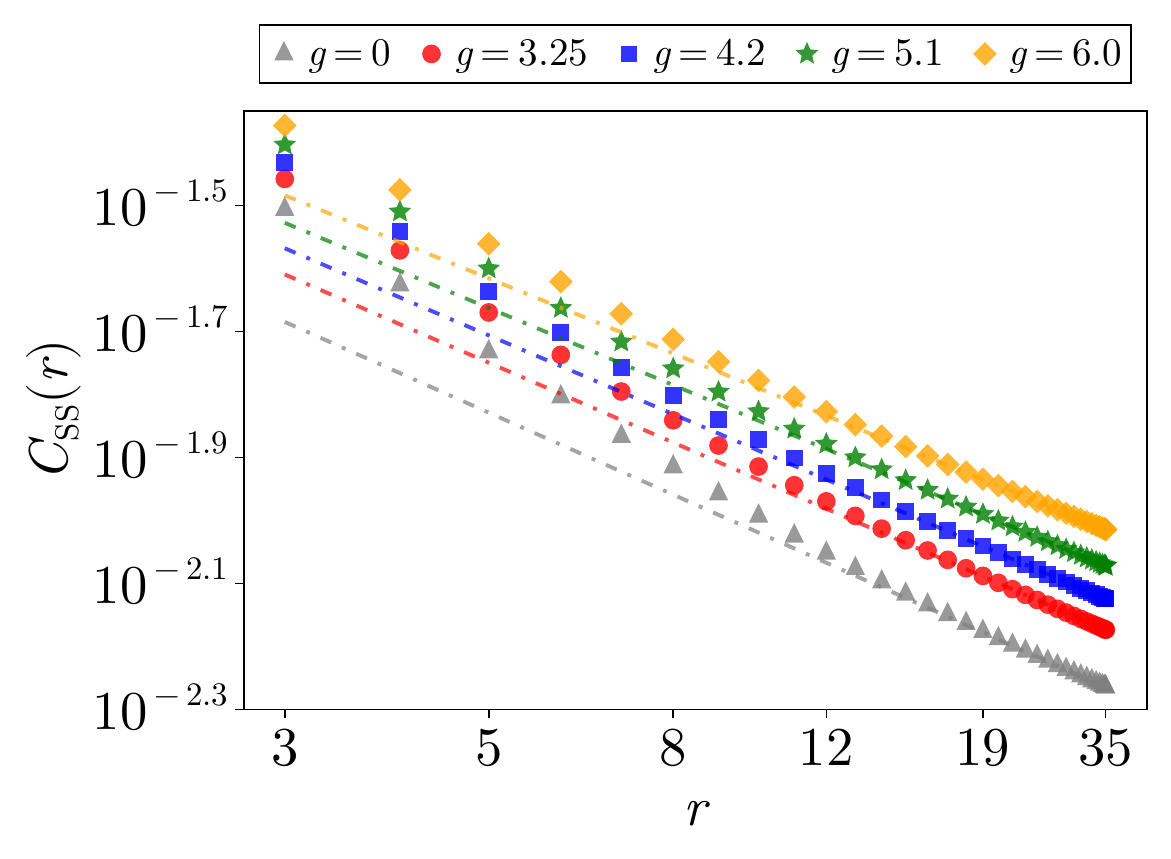}
\caption{\textbf{SS pairing correlations for varying cavity coupling.} DMRG results for $C_{\mathrm{SS}}(r)$ are shown as a function of the conformal distance $d(r|L)$ for several coupling strengths at fixed cavity frequency $\omega = 40$. The dash-dotted lines indicate power-law fits to the data. Tick labels on the horizontal axis indicate the corresponding bare distance $r$.}
\label{Fig_CSS_vs_d_various_g_w40}
\end{figure}

\hspace{-0.35cm}\textbf{Enhancement of superconducting correlations.}
We study the ground state of the Hamiltonian in Eq.~\eqref{eq:hamiltonian} using DMRG simulations \cite{schollwock2011ann} on systems of length $L = 72$ with periodic boundary conditions. Figure~\ref{Fig_CSS_vs_d_various_g_w40} shows $C_{\mathrm{SS}}(r)$ as a function of $d(r|L)$ for increasing coupling strength $g$ at fixed cavity frequency $\omega = 40$. The pairing correlation $C_{\mathrm{SS}}(r)$ follows a power-law decay consistent with Luttinger-liquid behavior. As $g$ increases, its amplitude grows and its decay becomes slower, indicating an enhancement of superconducting correlations induced by the cavity field compared to the isolated Hubbard lattice. This behavior is illustrated in Fig.~\ref{fig:system}(d).

\begin{figure*}[t]
\centering
\begin{minipage}[t]{0.49\textwidth}
  \raggedright \textbf{(a)}\\
  \centering
  \includegraphics[width=\textwidth, trim=0 10 0 0, clip]{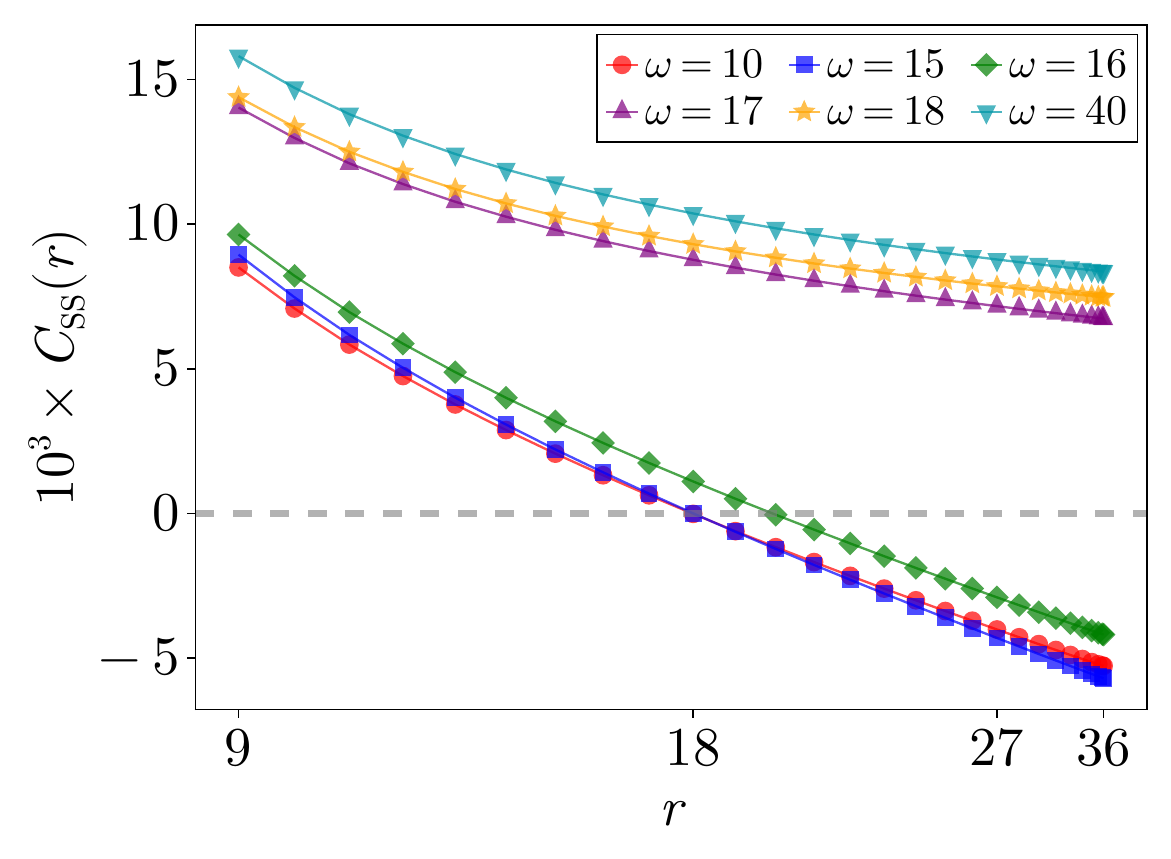}
\end{minipage}\hfill
\begin{minipage}[t]{0.49\textwidth}
  \raggedright \textbf{(b)}\\
  \centering
  \includegraphics[width=\textwidth, trim=0 10 0 0, clip]{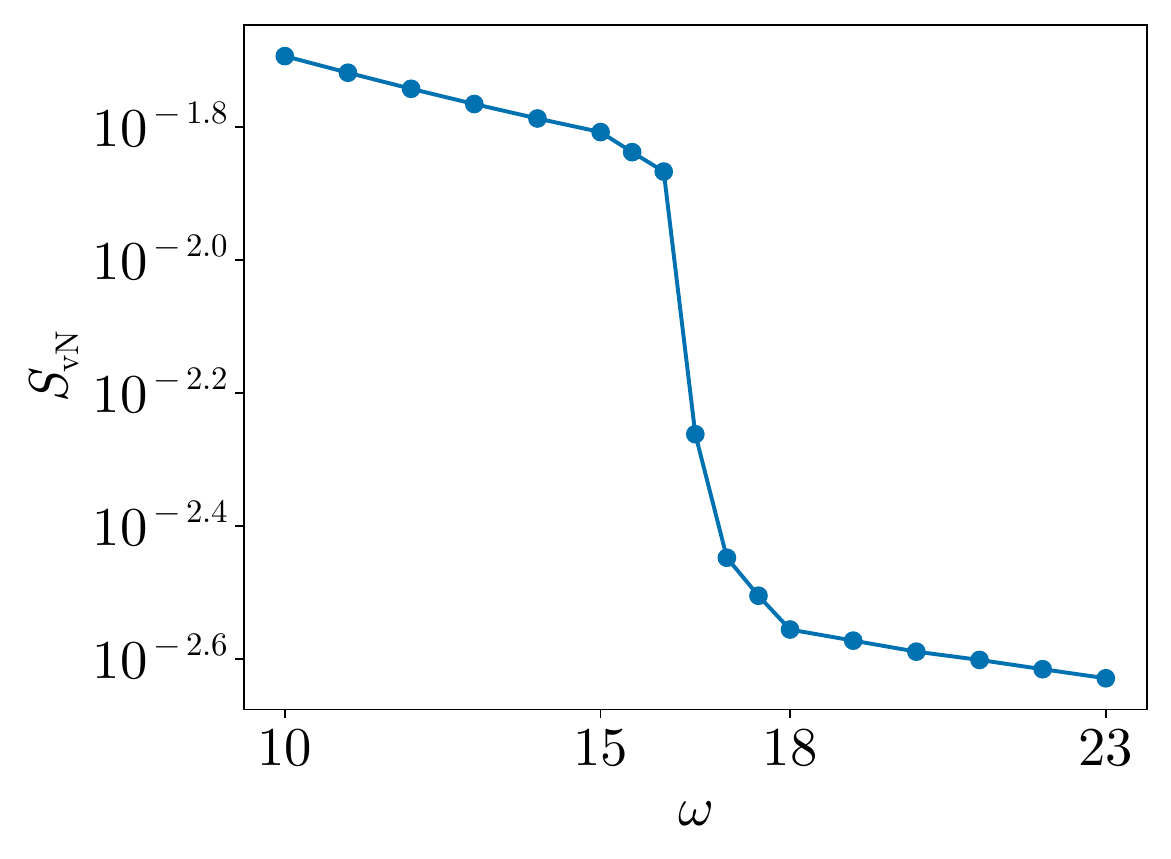}
\end{minipage}
\caption{\textbf{SS pairing correlations and light--matter entanglement for varying cavity frequency.} Both panels are obtained at fixed coupling strength $g = 5.0$. (a) DMRG results for $C_{\mathrm{SS}}(r)$ as a function of the conformal distance $d(r|L)$ for several cavity frequencies, $\omega = 10, 15, 16, 17, 18, 40$. The gray dashed line indicates $C_{\mathrm{SS}} = 0$, and the horizontal-axis tick labels indicate the bare distance $r$, with $18$ and $36$ corresponding to $r=L/4$ and $L/2$ for a system of size $L=72$. (b) Light--matter entanglement entropy as a function of the cavity frequency $\omega$.}
\label{Fig_CSS_SvN_various_w}
\end{figure*}

We further examine how the enhancement of SS correlations depends on the cavity frequency by performing calculations for several $\omega$ at fixed $g=5.0$. The SS correlations exhibit a pronounced frequency dependence, as shown in Fig.~\ref{Fig_CSS_SvN_various_w}(a). The curves do not vary smoothly with $\omega$, but instead cluster into two groups. For $18 \lesssim \omega \lesssim 40$, the SS correlations exhibit power-law decay, similar to the behavior shown in Fig.~\ref{Fig_CSS_vs_d_various_g_w40}. As $\omega$ is reduced within this range, the amplitude of the SS correlations decreases and the decay becomes faster, indicating that lowering the frequency weakens the enhancement effect. By contrast, for $4 \lesssim \omega \lesssim 15$, the correlations become negative over a continuous range of distances, indicating a qualitatively different structure of the SS correlations. In particular, $C_{\mathrm{SS}}(L/4)$ and $C_{\mathrm{SS}}(3L/4)$ are approximately zero for all frequencies in this group. In the intermediate frequency regime $15 \lesssim \omega \lesssim 18$, the SS pairing correlations lose their power-law scaling and cross zero. 

This change in the SS pairing correlations is also reflected in the light--matter entanglement, quantified by the bipartite von Neumann entropy, as shown in Fig.~\ref{Fig_CSS_SvN_various_w}(b). The data points for $\omega \lesssim 15$ and $\omega \gtrsim 18$ each exhibit an approximately exponential dependence on the cavity frequency, with a sharp jump between these two regimes. Moreover, the charge structure factor loses its linear behavior near zero momentum below the intermediate region $15 \lesssim \omega \lesssim 18$ (see Supplementary Fig.~1). We therefore identify a critical frequency $\omega_c$ with $15 \lesssim \omega_c \lesssim 18$ for $g=5.0$, below which the system departs from the Luttinger-liquid regime.

\begin{figure}[b]
\centering
\includegraphics[width=1.0\columnwidth, trim=0 10 0 0, clip]{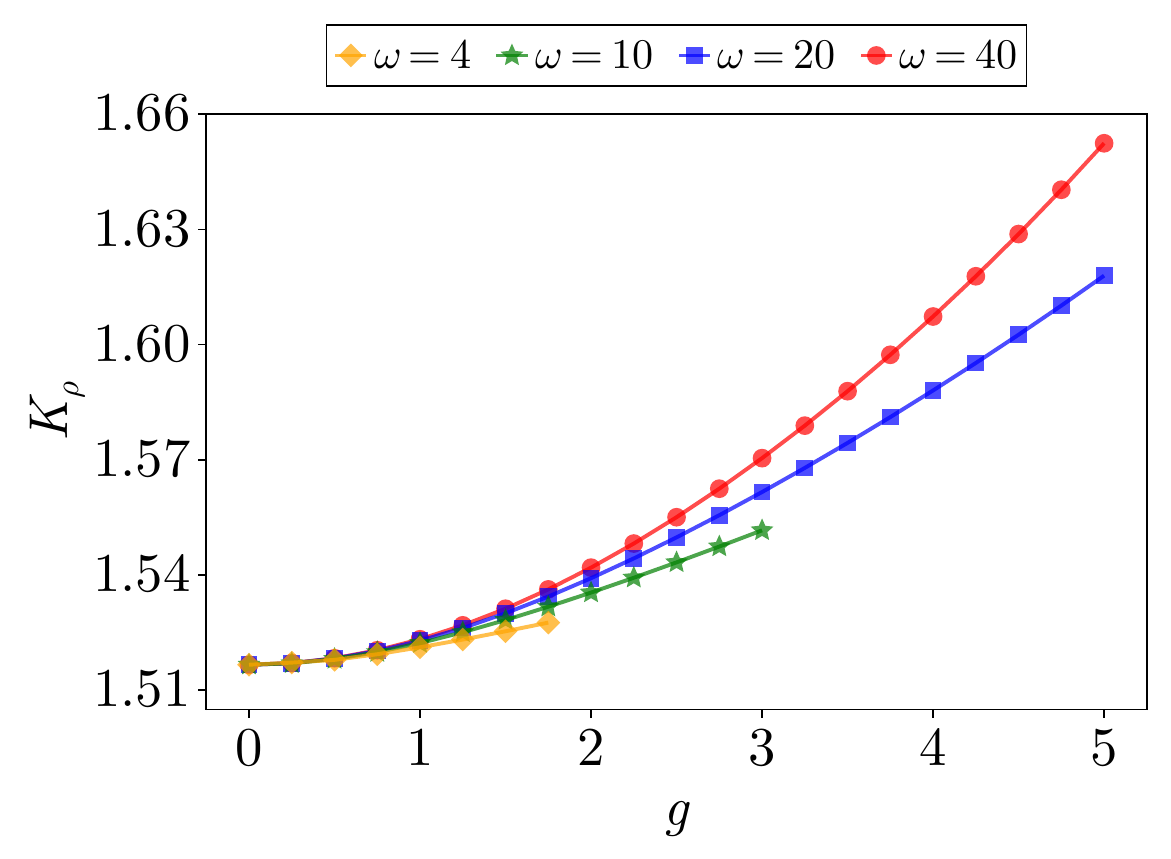}
\caption{\textbf{Luttinger parameter $K_\rho$ as a function of cavity coupling.} The Luttinger parameter $K_\rho$ extracted from the charge structure factor is shown as a function of the coupling strength $g \in [0, 5]$ for cavity frequencies $\omega = 4, 10, 20, 40$. For $\omega = 4$ and $10$, the data points end at $g = 1.75$ and $g = 3.0$, respectively, because the system is no longer a Luttinger liquid beyond the critical coupling strength $g_c$.}
\label{Fig_Krho_vs_g_multi_omega}
\end{figure}

Within the Luttinger-liquid regime, $K_\rho$ can be extracted from the SS pairing correlation decay exponent and the charge structure factor near zero momentum (see Methods and Supplementary Information, Secs.~II and V~C)~\cite{ejima2006phisb}. Figure~\ref{Fig_Krho_vs_g_multi_omega} shows the value of $K_\rho$ extracted from the structure factor as a function of the coupling strength $g$, at various cavity frequencies. Within the Luttinger-liquid regime, $K_\rho$ increases monotonically with $g$, signaling a progressive enhancement of superconducting correlations. However, as the frequency is reduced, this enhancement effect is greatly weakened. The critical coupling strength $g_c$ can be defined analogously to $\omega_c$. For a fixed $\omega$, as $g$ increases beyond $g_c$, the Luttinger-liquid theory no longer applies. As shown in Fig.~\ref{Fig_Krho_vs_g_multi_omega}, $g_c$ decreases as the frequency is reduced.

\hspace{-0.35cm}\textbf{Effective Hamiltonian.}
To identify the physical origin of the cavity-enhanced SS correlations and of their frequency dependence, we derive an effective Hamiltonian in the limit $\omega \gg t$ and analyze it within Luttinger-liquid theory. We write the Hamiltonian in units of the photon energy as
\begin{equation}
\label{eq:Heff_BasicStructure}
    \hat{H}' = \frac{\hat H}{\omega} = \hat{H}_0 + \frac{1}{\omega}\hat{H}_1,
    \qquad \hat H_0 = \hat a^\dagger\hat a,
\end{equation}
where $\hat H_0$ is the dominant term and $\hat H_1$ is the perturbative term that collects the remaining terms of Eq.~\eqref{eq:hamiltonian}. We apply a Schrieffer--Wolff transformation to block-diagonalize $\hat H'$ in the photon-number basis~\cite{sentef2020prr, sueiro2025arxiv}. Sectors with different photon numbers are thereby decoupled, and the ground state lies in the vacuum sector. The effective Hamiltonian then takes the form (see Supplementary Information, Sec.~III~B, for detailed derivations):
\begin{equation}\label{eq:heff}
\hat H^{\mathrm{eff}} = \hat H^{\mathrm{EHM}}\big|_{\tilde{t}}
- \frac{t^2}{\omega} \left( D^K \hat{K}^2 + D^J \hat{J}^2 \right).
\end{equation}
The term $\hat H^{\mathrm{EHM}}\big|_{\tilde{t}}$ represents the bare EHM Hamiltonian with the cavity-renormalized electron hopping amplitude $\tilde{t} = e^{-g^2/2L}\,t$. The operators $\hat{K}$ and $\hat{J}$ are the dimensionless total kinetic and current operators, respectively, given by $\hat{K} = \sum_{i,\sigma} \left( \hat c^\dagger_{i\sigma} \hat c^{}_{i+1,\sigma} + \mathrm{h.c.} \right)$ and $\hat{J} = i\sum_{i,\sigma} \left( \hat c^\dagger_{i\sigma} \hat c^{}_{i+1,\sigma} - \mathrm{h.c.} \right)$. In addition, $D^K$ and $D^J$ are coefficients that depend on the normalized light--matter coupling $g/\sqrt {L}$, given by
\begin{equation}\label{eq:DKJ}
D^{K(J)} = e^{-g^2/L} \sum_{\mathclap{\substack{m>0 \\ m\,\mathrm{even\,(odd)}}}} \frac{(g^2/L)^m}{m(m!)}.
\end{equation}
The index $m$ enumerates the $m$-photon-assisted hopping processes shown in Fig.~\ref{fig:system}(c). The Peierls-phase matrix element $\langle 0|e^{i\frac{g}{\sqrt{L}}(\hat a^\dagger+\hat a)}|m\rangle$ is real for even $m$ and imaginary for odd $m$. Since real (imaginary) matrix elements contribute to the kinetic (current) term (see Supplementary Information, Secs.~III~A and III~B), hopping processes assisted by even (odd) $m$ combine into $D^K$ ($D^J$).

The Hamiltonian in Eq.~\eqref{eq:heff} can be further simplified by applying a mean-field decomposition to $\hat K^2$, writing $\hat K = K_0 + \delta\hat K$, where $\delta\hat K$ is the fluctuation and $K_0 = \langle\hat K\rangle$ is the ground-state expectation value. We approximate $K_0$ by its free-fermion value $4L/\pi$ at half filling, which provides a strict upper bound on $K_0$. With $\delta\hat K^2$ neglected, the $\hat K^2$ term further renormalizes $\tilde t$ to $t_{\mathrm{eff}} = \tilde t + 2t^2K_0D^K/\omega$ (see Supplementary Information, Sec.~III~D), and the effective Hamiltonian reads
\begin{equation}\label{eq:heff_mf}
\hat H^{\mathrm{eff}} \simeq \hat H^{\mathrm{EHM}}\big|_{t_{\mathrm{eff}}}
- \frac{t^2}{\omega} D^J \hat J^2 .
\end{equation}

The contributions from $\tilde{t}$ and the $\hat{K}^2$ term to the effective hopping $t_{\mathrm{eff}}$ lead to competing effects. This can be clearly observed in the low-$g$ approximation. Expanding $\tilde t$ to leading order in $g^2/L$, $\tilde t\simeq t\,(1-g^2/2L)$, and keeping the lowest-order term of $D^K$, $D^K\simeq g^4/4L^2$, together with $K_0=4L/\pi$, we obtain the effective hopping
\begin{equation}\label{eq:teff_expansion}
t_{\mathrm{eff}} \simeq t - \frac{g^2t}{2L} + \frac{2g^4 t^2}{\pi \omega L}
= t \left[ 1 - \frac{g^2}{2L}\left(1 - \frac{4g^2 t}{\pi\omega}\right) \right].
\end{equation}
In the high-frequency limit, the hopping is reduced by $g^2t/2L$, a frequency-independent suppression. The term $4g^2t/\pi\omega$ counteracts this suppression, so the net reduction of $t_{\mathrm{eff}}$ becomes weaker at lower frequencies. Both corrections scale as $1/L$ at fixed $g$, so the cavity-induced renormalization vanishes in the thermodynamic limit. Here, $t_{\mathrm{eff}}\to t$ and the bare EHM is recovered, consistent with the $1/\sqrt{L}$ normalization of the coupling in Eq.~\eqref{eq:hamiltonian}.

The SW expansion is valid only when the block-off-diagonal part of $\hat H_1/\omega$ remains small compared with the unit level spacing of $\hat H_0$. The dominant contribution of $\hat H_1/\omega$ connects the zero- and two-photon subspaces and has a dimensionless ground-state magnitude (see Supplementary Information, Sec.~III~C)
\begin{equation}\label{eq:SW_epsilon_SW_FS}
\epsilon_{\mathrm{SW}} = \frac{2\sqrt{2}}{\pi}\frac{t}{\omega}\, g^2 e^{-g^2/2L}.
\end{equation}
We adopt the criterion $\epsilon_{\mathrm{SW}} \leq 0.15$ throughout this work. Since $\epsilon_{\mathrm{SW}}$ grows monotonically with $g$ over the coupling range considered here, this criterion defines a maximum coupling $g_{\max}$, which increases with $\omega$. This frequency dependence is consistent with the trend of $g_c$ observed numerically.

\hspace{-0.35cm}\textbf{Luttinger-liquid analysis.}
In one dimension, the low-energy properties of many interacting fermionic systems are described by Luttinger-liquid theory~\cite{Giamarchi, voit1995rpp, schulz2000fermi}. Linearizing the dispersion around the Fermi points $\pm k_F$ separates the low-energy fermions into left- and right-moving branches, and bosonization then expresses the interacting problem in terms of bosonic charge and spin excitations~\cite{miranda2003bjp, Giamarchi}. The low-energy physics is then governed by the Luttinger parameters $K_\rho$ and $K_\sigma$ for the charge and spin sectors, respectively, whose renormalized values are obtained via RG analysis~\cite{voit1992prb, tsuchiizu2002prl, tsuchiizu2004prb}. For a gapless charge sector, $K_\rho < 1$ ($> 1$) corresponds to effectively repulsive (attractive) electron interactions. Here we derive an analytical expression for $K_\rho$ from the effective Hamiltonian in Eq.~\eqref{eq:heff_mf}. This expression makes the dependence of $K_\rho$ on the cavity parameters explicit.

Within the Luttinger-liquid framework, $g$-ology expresses the interaction Hamiltonian in terms of scattering processes near the Fermi points and classifies them into inter- and intra-branch forward scattering ($g_{2\parallel}$, $g_{2\perp}$ and $g_{4\parallel}$, $g_{4\perp}$, respectively), backscattering ($g_{1\parallel}$, $g_{1\perp}$), and umklapp scattering ($g_{3\parallel}$, $g_{3\perp}$)~\cite{Giamarchi, voit1995rpp}. Here $\parallel$ and $\perp$ denote interactions between electrons with the same and opposite spins, respectively. The expressions for these couplings in terms of $U$ and $V$ of the EHM at half filling are given in the Supplementary Information, Sec.~IV~A. The forward-scattering couplings in the charge and spin basis are $g_{i\rho} = g_{i\parallel} + g_{i\perp}$ and $g_{i\sigma} = g_{i\parallel} - g_{i\perp}$, with $i = 2, 4$. Furthermore, the $g_{1\parallel}$ term takes the same form as the $g_{2\parallel}$ term but with the opposite sign. Thus $g_{1\parallel}$ also contributes to the forward-scattering channel, yielding the effective couplings $g_{2\nu}^{\mathrm{eff}} = g_{2\nu} - g_{1\parallel}$ with $\nu = \rho, \sigma$~\cite{nakamura1999jpsj, tsuchiizu2002prl, voit1995rpp, voit1992prb}. The charge Luttinger parameter takes the form~\cite{Giamarchi, voit1995rpp, schulz2000fermi, miranda2003bjp, voit1992prb}
\begin{align}
K_\rho &= \left[\frac{2\pi v_F + g_{4\rho} - g_{2\rho}^{\mathrm{eff}}}{2\pi v_F + g_{4\rho} + g_{2\rho}^{\mathrm{eff}}}\right]^{1/2} \nonumber \\
&= \left[1 + \frac{-U - 6V}{2\pi t_{\mathrm{eff}} + U + 5V}\right]^{1/2}, \label{eq:Krho_eff}
\end{align}
where $v_F = 2t_{\mathrm{eff}}$ is the Fermi velocity. Since $U, V < 0$, $K_\rho$ decreases with $t_{\mathrm{eff}}$. The net suppression of $t_{\mathrm{eff}}$ by the cavity therefore makes $K_\rho$ increase with $g$ for $g < g_{\max}$, and this enhancement is weaker at lower $\omega$.

At half filling, umklapp scattering processes~\cite{Giamarchi, voit1995rpp}, which are not yet included in Eq.~\eqref{eq:Krho_eff}, play a crucial role in determining the low-energy physics. The SS phase lies in a charge-gapless and spin-gapped regime~\cite{penc1994prb}, corresponding to a Luther--Emery liquid, in which $g_{1\perp} < 0$ pins the spin degrees of freedom at low energies. With the spin sector frozen, the parallel and antiparallel umklapp processes acquire the same low-energy form, so that $g_{3\parallel}$ can be absorbed into $g_{3\perp}$, yielding $g_{3\perp}^{\mathrm{eff}} = g_{3\perp} - \operatorname{sgn}(g_{1\perp}) g_{3\parallel}$~\cite{Giamarchi, voit1995rpp}. Including the umklapp scattering, the charge sector is described by a quantum sine-Gordon Hamiltonian~\cite{Giamarchi, voit1995rpp, miranda2003bjp}. The RG procedure progressively lowers the momentum cutoff around the Fermi points by integrating out higher-energy modes. This generates flow equations for $K_\rho$ and $g_{3\perp}^{\mathrm{eff}}$, with Eq.~\eqref{eq:Krho_eff} providing the initial value of $K_\rho$. The spin sector obeys analogous equations for $K_\sigma$ and $g_{1\perp}$. Solving these flow equations (see Methods and Supplementary Information, Sec.~IV~B), we find that $g_{3\perp}^{\mathrm{eff}}$ flows to zero and $K_\rho$ approaches a finite renormalized value $K_\rho^*$. Meanwhile, $g_{1\perp}$ flows to strong coupling, indicating a finite spin gap~\cite{Giamarchi, voit1995rpp, miranda2003bjp}.

\begin{figure}[t]
\centering
\includegraphics[width=1.0\columnwidth, trim=0 10 0 0, clip]{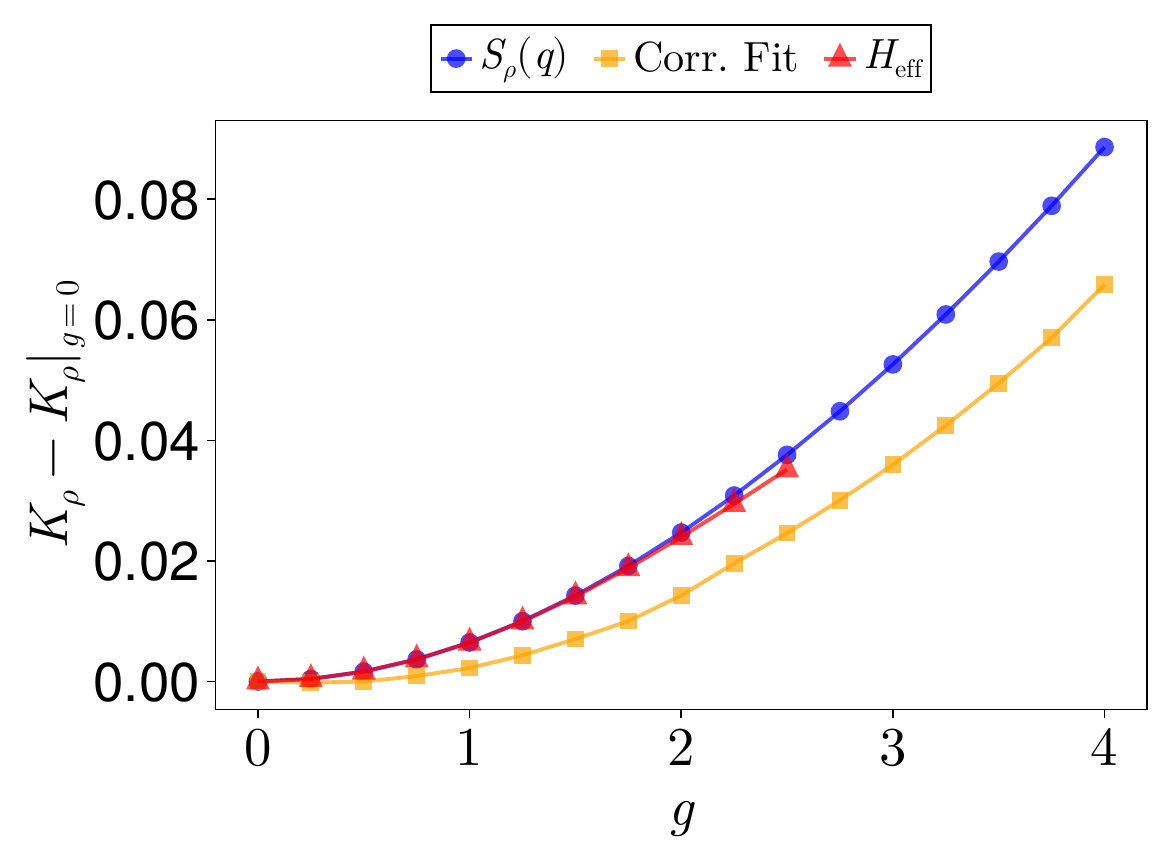}
\caption{\textbf{Change in $K_\rho$ induced by cavity coupling.} $\Delta K_\rho(g)$ is shown as a function of the coupling strength $g$ at $\omega = 40$. Red, blue, and orange lines correspond to the analytical method, the numerical charge structure factor, and the pairing correlation decay exponent, respectively.}
\label{fig:analytical_comparison}
\end{figure}

We compare the cavity-induced change in the Luttinger parameter, $\Delta K_\rho(g)=K_\rho(g) - K_\rho(0)$, obtained analytically (using $K_\rho^*$) and extracted from the numerical data. As shown in Fig.~\ref{fig:analytical_comparison}, the values of $\Delta K_\rho$ extracted from the charge structure factor show excellent agreement with the analytical result, while those obtained from the pairing correlation decay exponent reproduce the same qualitative trend, supporting the analytical approach. All three approaches consistently demonstrate the enhancement of pairing correlations as a result of coupling the electronic system to a cavity.

\hspace{-0.35cm}\textbf{Current--current interaction.} 
Finally, we consider the current--current term in Eq.~\eqref{eq:heff_mf}. At half filling, the current operator reduces to the charge zero-mode operator, $\hat J = -2\sqrt{2}\,\hat J_\rho$. As a result, the current--current term acts only on the zero-momentum sector of the Luttinger Hamiltonian, reducing the current velocity and violating the conventional velocity relation of Luttinger liquids~\cite{Giamarchi, miranda2003bjp, nguyen2026arxiv}. Since the decay exponent of the SS pairing correlation is governed by finite-momentum charge fluctuations, the current--current term leaves the exponent $1/K_\rho^*$ unchanged (see Supplementary Information, Sec.~V~D). This is consistent with the unchanged correlation exponents found for a noninteracting spinless fermion chain in a cavity compared with the cavity-free chain~\cite{nguyen2026arxiv}.

\section*{Discussion}

In this work, we have demonstrated that coupling to a cavity enhances singlet pairing correlations in the SS phase of the half-filled 1D EHM. The enhancement grows with the light--matter coupling and with the frequency of the cavity. Above a critical coupling $g_c$, which increases with $\omega$, the SS correlations change qualitatively and no longer exhibit the power-law behavior described by the Luttinger-liquid theory. An analytical framework combining the SW transformation, Luttinger-liquid theory, $g$-ology, and RG analysis reveals that the pairing enhancement originates from a cavity-induced renormalization of the electron hopping. Specifically,  a frequency-independent hopping suppression competes with a hopping enhancement proportional to $1/\omega$. The net hopping suppression, and hence the pairing enhancement, grows with the coupling $g$ and the cavity frequency $\omega$. The remaining virtual-photon-mediated current--current interaction leaves the renormalized Luttinger parameter $K_\rho^*$ unchanged. The framework yields an analytical expression for $K_\rho$ that captures the trend obtained from the charge structure factor very well.

These results reveal a new route for manipulating superconducting correlations in strongly correlated systems through cavity engineering. The analytical framework developed here further provides a microscopic description of such cavity-induced effects and lays the groundwork for future theoretical and experimental studies in cavity-coupled quantum materials.

Several directions remain open for future investigation. Extending the analytical framework to the low-frequency regime would provide a more comprehensive picture of the frequency dependence. It is also promising to explore whether cavities can likewise enhance triplet superconductivity, given candidate quasi-1D spin-triplet superconductors such as (TMTSF)$_2$PF$_6$~\cite{lee2002prl} and K$_2$Cr$_3$As$_3$~\cite{zuo2017prb}. Moreover, extending the present study to more complex geometries, such as ladder~\cite{dolfi2015prb, padma2025prx} and two-dimensional~\cite{kozin2025prb, wang2026arxiv} systems, would enable the cavity-engineered enhancement of superconducting correlations to be investigated in models relevant to a broader range of correlated quantum materials. Finally, the robustness of this enhancement in realistic cavity systems could be assessed by incorporating photon dissipation~\cite{sueiro2026arxiv, chakraborty2021prl}.

\section*{Methods}

\hspace{-0.35cm}\textbf{DMRG simulations.}
All ground-state calculations have been performed using the DMRG method~\cite{schollwock2011ann} implemented with the ITensor library~\cite{itensor, itensor_release}. We simulate systems of length $L = 72$ with $U=-2.0$ and $V=-0.3$ under periodic boundary conditions. The system consists of fermionic sites with conserved quantum numbers and a single bosonic site, on which the photon number is not conserved. The photon Hilbert space is truncated at a maximum photon number of $n_{\mathrm{max}} = 200$. We have verified convergence with respect to this truncation for all calculations. We retain up to $\chi = 12000$ states to accurately capture the ground state, with the specific bond dimension depending on the system parameters (see Supplementary Information, Sec.~I, for details). Within the critical region, $g = 5.0$ and $15 < \omega < 18$, full convergence could not be established within this bond dimension. However, no quantitative conclusions are drawn from these data.

\hspace{-0.35cm}\textbf{Extraction of $K_\rho$.}
The Luttinger parameter $K_\rho$ is extracted from the charge structure factor $S_\rho(q)$, defined as
\begin{equation}\label{eq:charge_structure_factor}
S_\rho(q) = \frac{1}{L}\sum_{j,l} e^{iq(j-l)} \left( \langle \hat n_j \hat n_l\rangle - \langle \hat n_j\rangle\langle \hat n_l\rangle \right).
\end{equation}
In the Luttinger-liquid framework, $S_\rho(q)$ exhibits a linear dependence near $q = 0$ with slope $K_\rho/\pi$~\cite{ejima2006phisb}. We fit the low-momentum behavior of $S_\rho(q)$ to extract $K_\rho$, as given by
\begin{equation}\label{eq:Krho_structure_factor}
K_\rho = \lim_{q\rightarrow 0}\frac{\pi S_\rho(q)}{q}.
\end{equation}
In practice, we perform a linear fit to the three lowest non-negative momenta, $q_n = 2\pi n/L$ with $n = 0, 1, 2$. We have verified that the extracted $K_\rho$ is unchanged when fitting any subset of these points throughout the Luttinger-liquid regime shown in Fig.~\ref{Fig_Krho_vs_g_multi_omega}.

We also extract $K_\rho$ independently from the SS pairing correlation function, which decays as $d(r|L)^{-1/K_\rho}$ in the Luther--Emery liquid framework~\cite{Giamarchi, voit1995rpp, tsuchiizu2004prb, tsuchiizu2002prl}. The exponent $1/K_\rho$ is obtained from a power-law fit of the correlation function, scanning the fitting window over left endpoints $r = 5$--$20$ with a minimum window length of ten sites. The final exponent is determined by the fitting window that provides the highest $R^2$.

\hspace{-0.35cm}\textbf{Schrieffer--Wolff transformation.}
The SW transformation is a perturbative method that projects out the high-energy degrees of freedom and yields an effective low-energy Hamiltonian. Here, a unitary transformation $e^{\hat{S}} \hat{H} e^{-\hat{S}}$ is performed to block-diagonalize the Hamiltonian in the photon-number basis~\cite{sentef2020prr, sueiro2025arxiv}. In the high-frequency regime, the ground state lies near the vacuum, so we define the zero-photon sector as the low-energy subspace. The effective Hamiltonian is given by
\begin{equation}\label{eq:sw}
\hat H^{\mathrm{eff}} = \hat P_0 \hat H_{00} \hat P_0 - \sum_{m > 0} \frac{\hat P_0 \hat H_{0m} \hat P_m \hat H_{m0} \hat P_0}{m\,\omega},
\end{equation}
where $\hat P_m$ is the projection operator onto the $m$-photon subspace and $\hat H_{mn} = \langle m|\hat H|n\rangle$ denotes a block of the full Hamiltonian in the photon-number basis, where $m$ and $n$ label the photon occupations. As a consistency check, we compare the ground-state energies obtained from the effective Hamiltonian~\eqref{eq:heff} and the full Hamiltonian~\eqref{eq:hamiltonian} in the Supplementary Information, Sec.~III~E.

\hspace{-0.35cm}\textbf{Renormalization group flow.}
The RG analysis is performed on the bosonized Luttinger Hamiltonian to determine the low-energy physics~\cite{Giamarchi, voit1995rpp}, by progressively integrating out high-energy modes while reducing the momentum cutoff near the Fermi points. The RG flow equations for the charge sector are given by
\begin{equation}\label{eq:rg_flow_charge}
\begin{aligned}
\frac{dK_\rho}{dl}
&=
-\frac{1}{2}K_\rho^2
\left(
\frac{g_{3\perp}^{\mathrm{eff}}}{\pi v_\rho}
\right)^2, \\
\frac{dg_{3\perp}^{\mathrm{eff}}}{dl}
&=
g_{3\perp}^{\mathrm{eff}}(2-2K_\rho),
\end{aligned}
\end{equation}
where $l$ is the flow parameter, $v_\rho$ is the charge velocity, and $g_{3\perp}^{\mathrm{eff}}$ is the effective umklapp coupling. These equations are numerically integrated to obtain the renormalized value $K_\rho^*$ at the fixed point. The spin sector obeys analogous equations, with $g_{3\perp}^{\mathrm{eff}}$ and $K_\rho$ replaced by $g_{1\perp}$ and $K_\sigma$. Further details are provided in the Supplementary Information, Sec.~IV~B.

\section*{Data availability}
The numerical data generated in this study, including the pairing correlation matrices, charge structure factors, and extracted Luttinger parameters, are available from the corresponding author upon reasonable request.

\section*{Code availability}
The DMRG simulations are performed in Julia using the ITensor library~\cite{itensor, itensor_release}. The custom code used to obtain the ground-state wave function, evaluate the observables, and solve the RG flow equations is available from the corresponding author upon reasonable request.

\makeatletter
\def\bibsection{\par\vskip 12pt\noindent\hfil\rule{0.5\columnwidth}{0.5pt}\hfil\par\vskip 12pt}
\makeatother

\section*{Acknowledgment}
This research was supported in part by the University of Pittsburgh Center for Research Computing and Data, RRID:SCR\_022735, through the resources provided. Specifically, this work used the HTC cluster, which is supported by NIH award number S10OD028483. ChatGPT and Claude were used to improve the language and readability of the manuscript. We reviewed all AI-assisted revisions and take full responsibility for the final manuscript.

\section*{Author contributions}
J.J.M.-A. conceived and supervised the project. H.S. and H.M. performed the numerical calculations. H.S. developed the analytical framework. H.S. wrote the manuscript with input from all authors. All authors discussed the results and contributed to the final manuscript.

\section*{Funding}
This work was supported by the Department of Mechanical Engineering and Materials Science at the University of Pittsburgh.

\section*{Competing interests}
The authors declare no competing interests.

\end{document}


\title{Supplementary Information for Cavity-Induced Enhancement of Singlet Pairing in a One-Dimensional Extended Hubbard Model}

\author{Haoyuan Shi}
\affiliation{Department of Mechanical Engineering and Materials Science, University of Pittsburgh, Pittsburgh, PA 15261, USA}
\author{Henry Margasak}
\affiliation{Department of Mechanical Engineering and Materials Science, University of Pittsburgh, Pittsburgh, PA 15261, USA}
\author{Juan José Mendoza-Arenas}
\email{jum151@pitt.edu}
\affiliation{Department of Mechanical Engineering and Materials Science, University of Pittsburgh, Pittsburgh, PA 15261, USA}
\affiliation{Department of Physics and Astronomy, University of Pittsburgh, Pittsburgh, PA 15261, USA}

\maketitle
\vspace{-1em}

\setcounter{equation}{0}
\setcounter{figure}{0}
\setcounter{table}{0}
\renewcommand{\theequation}{S\arabic{equation}}
\renewcommand{\thetable}{\arabic{table}}
\renewcommand{\figurename}{Supplementary Figure}
\renewcommand{\tablename}{Supplementary Table}

\section{Details of the DMRG Calculations}

Throughout the main text, we simulate systems of length $L = 72$ with $U = -2.0$ and $V = -0.3$ under periodic boundary conditions. Unless otherwise stated, the numerical results presented in this Supplementary Information are obtained for the same system size. The system consists of fermionic sites with conserved quantum numbers and a single bosonic site, on which the photon number is not conserved.  

The photon Hilbert space is truncated at a maximum occupancy of $n_{\max} = 200$, far exceeding the average photon occupation $\langle N\rangle < 1$ found in all calculations. To verify convergence with respect to this cutoff, we note that the photon population grows with increasing $g$ and decreasing $\omega$. We therefore repeated the calculations with 20 additional photonic states for the two most demanding cases, the largest coupling ($\omega = 10.0$, $g = 5.0$) and the lowest frequency ($\omega = 4.0$, $g = 1.75$). All observables, including the local charge density and double occupancy, the density--density, spin--spin, and on-site pairing correlations, the charge structure factor, the photon-number statistics (mean, second moment, variance, and Fano factor), and the light--matter entanglement entropy, changed by less than $1\%$.

DMRG calculations are terminated once the relative energy difference between successive sweeps, $|E_{n-1} - E_n|/|E_n|$, falls below $10^{-9}$, where $E_n$ is the energy at sweep $n$. We tested this criterion by tightening the tolerance to $10^{-10}$. Since DMRG convergence is most difficult near phase boundaries, we performed this test for two cases close to the critical region, $\omega = 4.0$, $g = 1.75$ and $\omega = 15.0$, $g = 5.0$. The relative changes of all observables remain below $1.5\%$.

The maximum bond dimension $\chi$ was chosen separately for each calculation, as summarized in Supplementary Table~\ref{tab:chi}. For calculations at various light--matter couplings $g$ and fixed frequency, convergence tests were performed at the largest $g$ within the Luttinger-liquid regime. For calculations at various frequencies and fixed coupling $g = 5.0$, since the system undergoes a transition as the frequency passes through the critical region, we used $\chi = 12000$ throughout to capture the physics near the transition. We performed the tests at the two frequencies bounding the critical region, $\omega = 15$ and $\omega = 18$. Each of these calculations was repeated with $\chi$ increased by $1000$. The resulting observables changed by less than $1\%$ in all cases, confirming that the reported results are converged with respect to the bond dimension. Within the critical region, $15 < \omega < 18$, the results are also obtained with $\chi = 12000$. However, full convergence could not be established within this bond dimension. Since we do not draw quantitative conclusions from this region, the main text relies only on the converged data outside this critical region.

\begin{table}[h]
\centering
\begin{tabular}{ccc}
\hline\hline
Calculation & Convergence Tests & $\chi$ \\
\hline
Fixed $\omega = 4$ & $g = 1.75$ & 10000 \\
Fixed $\omega = 10$ & $g = 3.0$ & 9000 \\
Fixed $\omega = 20$ & $g = 5.0$ & 8000 \\
Fixed $\omega = 40$ & $g = 6.0$ & 8000 \\
\hline
Fixed $g = 5.0$ & $\omega = 15$ & 12000 \\
Fixed $g = 5.0$ & $\omega = 18$ & 12000 \\
\hline\hline
\end{tabular}
\caption{\textbf{Maximum bond dimensions used in the DMRG simulations.} For each calculation, the second column gives the parameters at which the convergence test was performed, and the third column gives the maximum bond dimension $\chi$ reached.}
\label{tab:chi}
\end{table}

\section{Linearity of the Charge Structure Factor}

\begin{figure}[t]
\centering
\includegraphics[width=0.5\linewidth]{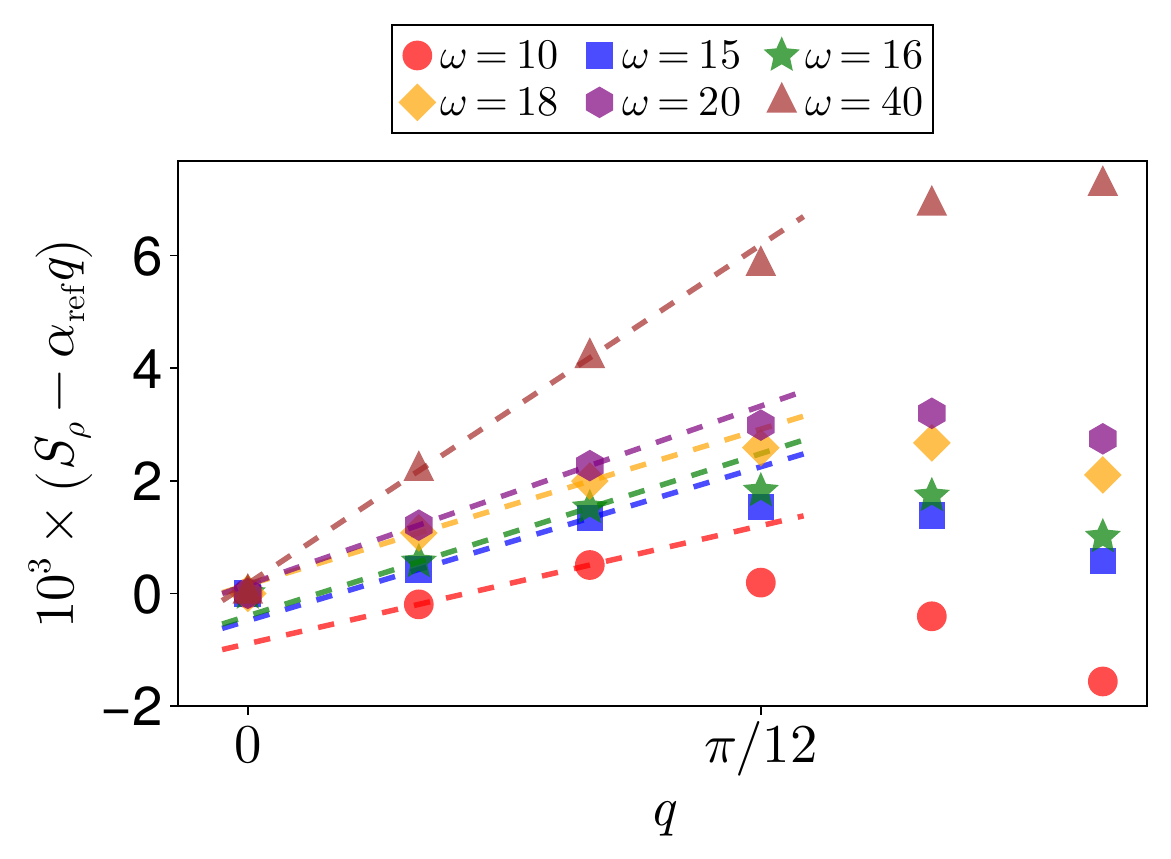}
\caption{\textbf{Linearity of the charge structure factor near zero momentum.} The charge structure factor is shown near zero momentum at $g = 5.0$ for $\omega = 10, 15, 16, 18, 20, 40$. For visual clarity, the same linear reference, $S_{\mathrm{ref}}(q) = \alpha_{\mathrm{ref}}\,q$ with $\alpha_{\mathrm{ref}} = 0.502$, is subtracted from each curve. The dashed lines are defined, for each curve, by the two points with $n = 1$ and $2$.}
\label{Fig_ChargeStructFactorDiff}
\end{figure}

The numerical charge Luttinger parameter can be obtained from a linear fit to the structure factor near zero momentum~\cite{ejima2006phisb}. In the main text, the linear fitting of the structure factor near the origin of momentum space is performed using the three lowest non-negative momenta, $q_n = 2\pi n/L$ with $n = 0, 1, 2$. To assess the sensitivity of the extracted charge Luttinger parameter to the choice of fitting window, we compare $K_\rho$ obtained from different subsets of the three lowest momentum data points. Supplementary Table~\ref{tab:Krho_fit} lists the results for several parameter sets, where $K_\rho(\{n\})$ denotes the $K_\rho$ extracted from the point set $\{n\}$. Within the Luttinger-liquid region (below $g_c$ or above $\omega_c$), the extracted values differ by at most $0.4\%$ across all fitting windows. The choice of fitting window therefore does not affect any of the conclusions drawn in the main text.

\begin{table}[h]
\centering
\begin{tabular}{lcccc}
\hline\hline
$(\omega, g)$ & $(40.0, 5.00)$ & $(20.0, 5.00)$ & $(10.0, 3.00)$ & $(4.0, 1.50)$ \\
\hline
$K_\rho(\{0,1\})$   & 1.655 & 1.621 & 1.554 & 1.527 \\
$K_\rho(\{0,2\})$   & 1.652 & 1.618 & 1.552 & 1.525 \\
$K_\rho(\{1,2\})$   & 1.649 & 1.615 & 1.549 & 1.523 \\
$K_\rho(\{0,1,2\})$ & 1.652(2) & 1.618(2) & 1.552(1) & 1.525(1) \\
\hline\hline
\end{tabular}
\caption{\textbf{Sensitivity of $K_\rho$ to the fitting window.} $K_\rho$ extracted from linear fits to different subsets of the three lowest non-negative momenta of $S_\rho(q)$. For the three-point fit, the number in parentheses gives the standard error in the last digit; two-point fits determine the line exactly and therefore have no fit error.}
\label{tab:Krho_fit}
\end{table}

The charge structure factor near zero momentum shows a clear deviation from linearity as the system passes through the critical region. Supplementary Figure~\ref{Fig_ChargeStructFactorDiff} shows the charge structure factor at $g=5.0$ for $\omega$ ranging from $10$ to $40$. For visual clarity, the same linear reference, $S_{\mathrm{ref}}(q)=\alpha_{\mathrm{ref}}q$, with $\alpha_{\mathrm{ref}}=0.502$, is subtracted from each charge structure factor. Each dashed line in Supplementary Fig.~\ref{Fig_ChargeStructFactorDiff} is defined by the two points with $n=1$ and $2$. For frequencies below the critical region, the lines exhibit a clear nonzero offset from the origin,  indicating a loss of linearity near zero momentum. 

\section{Effective Hamiltonian}
\subsection{Peierls-phase decomposition}

Following Ref.~\cite{li2020prl}, we introduce the light--matter coupling through the Peierls phase in the hopping term. In the long-wavelength limit considered here, the hopping term acquires the Peierls phase as
\begin{equation}\label{eq:SW_Peierls_phase}
e^{i\hat \phi_{ij}}\,\hat c^\dagger_{i\sigma}\hat c_{j\sigma},
\end{equation}
where
\begin{equation}\label{eq:SW_phi_def}
\hat \phi_{ij} = \frac{g}{\sqrt{L}}\xi_{ij}(\hat a^\dagger+\hat a).
\end{equation}
Here $\xi_{ij}=\pm 1$ encodes the hopping direction, with $\xi_{ij}=1$ for $i<j$ and $\xi_{ij}=-1$ for $i>j$. With this convention, the full Hamiltonian is given by Eq.~(1) in the main text. The matrix element of the Peierls phase in the photon-number basis is~\cite{li2020prl}
\begin{equation}\label{eq:SW_Peierls_matrix_element}
\begin{aligned}
    D_{nm}
    &\equiv
    \bra n e^{i\hat\phi_{ij}} \ket m \\
    &=
    i^{|n-m|}
    e^{-\frac{g^2}{2L}}
    \sum_{k=0}^{\min(n,m)}
    \frac{(-1)^k \left(\frac{g}{\sqrt{L}}\right)^{2k+|n-m|}}
    {k!\left(k+|n-m|\right)!}
    \sqrt{\frac{\max(n,m)!}{\min(n,m)!}}
    \frac{\min(n,m)!}{\left[\min(n,m)-k\right]!},
\end{aligned}
\end{equation}
where we have set $\xi_{ij}=1$. For the opposite hopping direction, $\xi_{ij}=-1$, the corresponding matrix element is given by the complex conjugate, $D_{nm}^{*}$. The coefficient is symmetric under exchanging the photon indices, $D_{mn}=D_{nm}$. For the photon vacuum sector, corresponding to $n=0$, the matrix element reduces to
\begin{equation}\label{eq:SW_Peierls_matrix_element_0m}
    D_{0m} = e^{-\frac{g^2}{2L}}
    \frac{\left(\frac{ig}{\sqrt{L}}\right)^m}{\sqrt{m!}} .
\end{equation}
For even $m$, $D_{0m}$ is real, whereas for odd $m$, $D_{0m}$ is purely imaginary.

\subsection{Schrieffer--Wolff transformation}
\label{sec:HeffDerivation}

In this section, we present the detailed derivation of the effective Hamiltonian, Eq.~(5) of the main text, in the high-frequency limit. We start from the full Hamiltonian, Eq.~(1) of the main text. We use a Schrieffer--Wolff (SW) transformation to block-diagonalize the Hamiltonian and project it onto the low-energy subspace. For this derivation, we follow Refs.~\cite{sentef2020prr, sueiro2025arxiv}.

In the high-frequency limit $\omega \to \infty$, we consider a rescaled Hamiltonian normalized by the photon energy $\hat{H}' = \hat{H}/\omega$, to prevent the energy from diverging. The rescaled Hamiltonian takes the form
\begin{equation}
\label{eq:Heff_BasicStructure}
    \hat{H}' = \hat{H}_0 + \frac{1}{\omega} \hat{H}_1,
\end{equation}
where $\hat H_0$ and $\hat H_1$ denote the dominant and perturbative parts of the Hamiltonian, respectively, and $1/\omega$ plays the role of the perturbative parameter. Explicitly, these two terms are given by
\begin{equation}
    \hat H_0=\hat a^\dagger\hat a,
\label{eq:SW_H0_def}
\end{equation}
and
\begin{equation}
    \hat H_1=
    -t\sum_{j,\sigma}\left(
    e^{i\frac{g}{\sqrt{L}}(\hat a^\dagger+\hat a)}
    \hat c^\dagger_{j\sigma}\hat c_{j+1,\sigma}
    +\mathrm{h.c.}
    \right)
    +U\sum_j\hat n_{j\uparrow}\hat n_{j\downarrow}
    +V\sum_j\hat n_j\hat n_{j+1}.
\label{eq:SW_H1_def}
\end{equation}
We define the projection operator $\hat P_m = \hat{I}_{\mathrm{el}} \otimes \ket{m}\bra{m}$, where $\hat{I}_{\mathrm{el}}$ is the identity operator of the electron space and $\ket{m}$ is the $m$-photon cavity state. The dominant term $\hat{H}_0$ is block-diagonal in the photon space, and its lowest-energy subspace is the zero-photon subspace, captured by $\hat P_0$. To block-diagonalize $\hat H'$, we introduce a block-off-diagonal anti-Hermitian generator $\hat S$, which is expanded in powers of $1/\omega$ as
\begin{equation}\label{eq:SW_S_ansatz}
    \hat S = \frac{1}{\omega} \hat S_1 + \frac{1}{\omega^2} \hat S_2 + \frac{1}{\omega^3} \hat S_3 + \cdots.
\end{equation}
We then apply the SW transformation
\begin{equation}\label{eq:SW_fundamental}
    \hat H'_{\mathrm{rot}} = e^{\hat S}\hat H'e^{-\hat S},
\end{equation}
such that $\hat H'_{\mathrm{rot}}$ is block-diagonal in the photon-number basis. Substituting Eq.~\eqref{eq:SW_S_ansatz} into Eq.~\eqref{eq:SW_fundamental} and expanding to second order in $1/\omega$, we obtain
\begin{equation}\label{eq:SW_expand}
\begin{aligned}
    \hat H'_{\mathrm{rot}} = &\hat H_0 + 
    \frac{1}{\omega} \left\{\hat H_1 + [\hat S_1, \hat H_0] \right\} 
     + \frac{1}{\omega^2} \left\{[\hat S_2, \hat H_0] + [\hat S_1, \hat H_1] 
    + \frac{1}{2}[\hat S_1, [\hat S_1, \hat H_0]]\right\} 
     + \mathcal{O}\!\left(\frac{1}{\omega^3}\right).
\end{aligned}
\end{equation}
To facilitate the derivation, we follow Ref.~\cite{sueiro2025arxiv} and decompose an operator into its block-diagonal and block-off-diagonal components with respect to the photon-number basis. We denote these components by the subscripts $D$ and $X$, respectively. For an operator $\hat O$, the corresponding components are defined as
\begin{equation}\label{eq:SW_proj_D}
    \hat O_D = \sum_{m=0}^{\infty} \hat P_m \hat O \hat P_m,
\end{equation}
\begin{equation}\label{eq:SW_proj_X}
    \hat O_X = \sum_{\substack{n,m=0 \\ n \neq m}}^{\infty} 
    \hat P_n \hat O \hat P_m.
\end{equation}
It is easy to prove that the commutator of a block-diagonal operator and a block-off-diagonal operator is block-off-diagonal, i.e., for arbitrary operators $\hat O'$ and $\hat O''$,
\begin{equation}\label{eq:SW_Commutator_X}
    \left[ \hat O_X', \hat O_D''\right]_X = \left[ \hat O_X', \hat O_D''\right],
\end{equation}
\begin{equation}\label{eq:SW_Commutator_D}
    \left[ \hat O_X', \hat O_D''\right]_D = 0.
\end{equation}

Imposing the block-diagonal condition on the rotated Hamiltonian gives
\begin{equation}
    \left[\hat H'_{\mathrm{rot}}\right]_X = 0 .
\end{equation}
The zeroth-order term is already block-diagonal, and the first-order block-diagonalization condition requires
\begin{equation}\label{eq:SW_1st_diag_derive_1}
    \left[\hat S_1, \hat H_0\right]_X = -\hat H_{1,X} .
\end{equation}
Substituting Eq.~\eqref{eq:SW_1st_diag_derive_1} into the second-order condition yields
\begin{equation}\label{eq:SW_2nd_diag_derive_1}
    \left [\hat S_2, \hat H_0\right]_X
    =
    -\left [\hat S_1, \hat H_{1,D}\right]_X
    - \frac{1}{2}\left [\hat S_1, \hat H_{1,X}\right]_X .
\end{equation}
Therefore, once $\hat S_1$ is determined, $\hat S_2$ can be chosen to satisfy the second-order condition.
We now determine $\hat S_1$ explicitly. Using Eqs.~\eqref{eq:SW_proj_D}, \eqref{eq:SW_proj_X}, and \eqref{eq:SW_Commutator_X}, together with the explicit form of $\hat H_0$, we evaluate Eq.~\eqref{eq:SW_1st_diag_derive_1} in the $(n,m)$ photon-number block. This gives
\begin{equation}\label{eq:SW_1st_diag_derive_2}
\begin{aligned}
    -\hat P_n \hat H_{1,X} \hat P_m & = \hat P_n \left[ \hat S_1, \hat a^\dagger \hat a\right]\hat P_m \\
    & = \hat P_n \hat S_1 \hat a^\dagger \hat a \hat P_m - \hat P_n \hat a^\dagger \hat a \hat S_1  \hat P_m \\
    & = \hat P_n \hat S_1 m \hat P_m - \hat P_n n \hat S_1  \hat P_m  \\
    & = (m-n)\hat P_n \hat S_1 \hat P_m .
\end{aligned}
\end{equation}
For $n\neq m$, Eq.~\eqref{eq:SW_1st_diag_derive_2} gives the block-off-diagonal elements of the generator,
\begin{equation}\label{eq:SW_S1_block}
\hat P_n\hat S_1\hat P_m = \frac{\hat P_n\hat H_{1,X}\hat P_m}{n-m}, \qquad n\neq m.
\end{equation}
Since $\hat H_{1,X}$ has no block-diagonal component, both sides of Eq.~\eqref{eq:SW_1st_diag_derive_2} vanish for $n=m$, so the block-diagonal elements of $\hat S_1$ are not determined. According to the block-off-diagonal construction of the generator, we set them to zero. Summing Eq.~\eqref{eq:SW_S1_block} over all blocks with $n\neq m$ gives the first-order generator
\begin{equation}\label{eq:SW_S1_expression}
\hat S_1 = \sum_{\substack{n,m=0 \\ n \neq m}}^{\infty} \frac{\hat P_n \hat H_{1,X} \hat P_m}{n-m}
= \sum_{\substack{n,m=0 \\ n \neq m}}^{\infty} \frac{\hat P_n \hat H_1 \hat P_m}{n-m}.
\end{equation}
We now evaluate the effective Hamiltonian in the photon vacuum sector. The block-diagonal part of the rotated Hamiltonian in Eq.~\eqref{eq:SW_expand} is projected onto the $n=0$ subspace and evaluated order by order in $1/\omega$. The zeroth-order term reads
\begin{equation}\label{eq:SW_Heff_0}
    \hat H_{\mathrm{rot}}^{'(0)} = \hat P_0 \hat a^\dagger \hat a \hat P_0 = 0 .
\end{equation}

The first-order term reads
\begin{equation}\label{eq:SW_Heff_1}
\begin{aligned}
    \hat H_{\mathrm{rot}}^{'(1)} & = \hat P_0 \hat H_{1,D} \hat P_0 + \hat P_0 \left[\hat S_1, \hat H_0\right]_D \hat P_0\\
    & = -t \sum_{j,\sigma} \left(
    D_{00}\ \hat c^\dagger_{j\sigma} \hat c_{j+1,\sigma} + \text{h.c.}
    \right)
    + U \sum_j \hat n_{j\uparrow} \hat n_{j\downarrow}
    + V \sum_j \hat n_j \hat n_{j+1} 
    = \hat H^{\mathrm{EHM}}\big|_{\tilde{t}},
\end{aligned}
\end{equation}
where $\hat H^{\mathrm{EHM}}\big|_{\tilde{t}}$ is the Hamiltonian of the extended Hubbard model with renormalized hopping $\tilde t$, defined by $\tilde{t} = D_{00}\ t = e^{-g^2/2L}\,t$. The term $\hat P_0[\hat S_1,\hat H_0]_D\hat P_0$ vanishes because $\hat S_1$ is block-off-diagonal and $\hat H_0$ is block-diagonal, so that $[\hat S_1,\hat H_0]_D=0$ by Eq.~\eqref{eq:SW_Commutator_D}.

Plugging Eqs.~\eqref{eq:SW_1st_diag_derive_1} and~\eqref{eq:SW_2nd_diag_derive_1} into the second-order term in Eq.~\eqref{eq:SW_expand}, we obtain
\begin{equation}\label{eq:SW_Heff_2_1}
\begin{aligned}
    \hat H_{\mathrm{rot}}^{'(2)}
    &=
    \hat P_0 \left[\hat S_2, \hat H_0\right]_D \hat P_0
    + \hat P_0 \left[\hat S_1, \hat H_{1,D}\right]_D \hat P_0
    + \frac{1}{2}\hat P_0 \left[\hat S_1, \hat H_{1,X}\right]_D \hat P_0 .
\end{aligned}
\end{equation}
The first two terms on the right-hand side vanish because $\hat S_2$ and $\hat S_1$ are block-off-diagonal, while $\hat H_0$ and $\hat H_{1,D}$ are block-diagonal, so that both commutators have no block-diagonal component by Eq.~\eqref{eq:SW_Commutator_D}. Expanding the commutator of the third term and substituting the definition of $\hat S_1$ in Eq.~\eqref{eq:SW_S1_expression}, $\hat H_1$ in Eq.~\eqref{eq:SW_H1_def}, and the block-off-diagonal projection in Eq.~\eqref{eq:SW_proj_X}, we obtain
\begin{equation}\label{eq:SW_Heff_2_2}
\begin{aligned}
    \hat H_{\mathrm{rot}}^{'(2)}
    & = \frac{1}{2}\hat P_0 \left[\hat S_1 \hat H_{1,X} - \hat H_{1,X}\hat S_1 \right]\hat P_0 
    = \frac{1}{2}
    \sum_{m\neq 0}
    \left[
    \frac{\hat P_0 \hat H_1 \hat P_m \hat H_1 \hat P_0}{0-m}
    -
    \frac{\hat P_0 \hat H_1 \hat P_m \hat H_1 \hat P_0}{m-0}
    \right] 
    =
    -\sum_{m\neq 0}
    \frac{\hat P_0 \hat H_1 \hat P_m \hat H_1 \hat P_0}{m}.
\end{aligned}
\end{equation}

The product $\hat P_0 \hat H_1 \hat P_m$ selects the component of $\hat H_1$ that connects the $m$-photon sector ($m \neq 0$) to the photon vacuum sector, so the term $\hat P_0 \hat H_1 \hat P_m \hat H_1 \hat P_0$ corresponds to the $m$-photon-assisted electron hopping. The on-site and nearest-neighbor interaction terms do not contribute because they are purely electronic and, therefore, preserve the photon number. The projection then gives
\begin{equation}\label{eq:SW_P0TPm}
\begin{aligned}
    \hat P_0 \hat H_1 \hat P_m
    =
    -t \sum_{j,\sigma}
    \left[
    D_{0m}\,
    \hat c^\dagger_{j\sigma}\hat c_{j+1,\sigma}
    +
    D_{0m}^{*}\,
    \hat c^\dagger_{j+1,\sigma}\hat c_{j\sigma}
    \right].
\end{aligned}
\end{equation}

To further simplify Eq.~\eqref{eq:SW_Heff_2_2}, we follow Ref.~\cite{sueiro2025arxiv} and rewrite the electron hopping in terms of kinetic and current operators. The local kinetic and current operators are
\begin{equation}\label{eq:SW_KJ_def}
    \hat K_j = \sum_{\sigma}
    \left(\hat c^\dagger_{j\sigma}\hat c_{j+1,\sigma} + \mathrm{h.c.} \right)
    ,\quad 
    \hat J_j = i \sum_{\sigma}
    \left(\hat c^\dagger_{j\sigma}\hat c_{j+1,\sigma} - \mathrm{h.c.} \right).
\end{equation}
These definitions imply
\begin{equation}\label{eq:SW_KJ_def_rev} 
    \sum_{\sigma} \hat c^\dagger_{j\sigma}\hat c_{j+1,\sigma} = \frac 1 2 \left( \hat K_j - i\hat J_j \right), \qquad
    \sum_{\sigma} \hat c^\dagger_{j+1,\sigma}\hat c_{j\sigma} = \frac 1 2 \left( \hat K_j + i\hat J_j \right).
\end{equation}
Substituting Eq.~\eqref{eq:SW_KJ_def_rev} into Eq.~\eqref{eq:SW_P0TPm}, we obtain
\begin{equation}\label{eq:SW_P0TPm_KJ}
\begin{aligned}
    \hat P_0 \hat H_1 \hat P_m 
    &= -\frac{t}{2}\sum_j
    \left[ D_{0m}\left(\hat K_j-i\hat J_j\right)
    + D_{0m}^{*}\left(\hat K_j+i\hat J_j\right)\right] 
    = -t\sum_j
    \left[ \frac{D_{0m}+D_{0m}^{*}}{2}\hat K_j
    + \frac{D_{0m}-D_{0m}^{*}}{2i}\hat J_j \right]\\
    &= -t\sum_j
    \left[D_{0m}^R\hat K_j
    +D_{0m}^I\hat J_j\right],
\end{aligned}
\end{equation}
where $D_{0m}^R = \operatorname{Re}(D_{0m})$ and $D_{0m}^I = \operatorname{Im}(D_{0m})$ denote the real and imaginary parts of the matrix element, respectively.

Substituting Eq.~\eqref{eq:SW_P0TPm_KJ} into Eq.~\eqref{eq:SW_Heff_2_2}, we obtain the second-order contribution to the effective Hamiltonian,
\begin{equation}\label{eq:SW_Heff_2_Final}
\begin{aligned}
    \hat H_{\mathrm{rot}}^{'(2)} 
    & = -t^2\sum_{m \neq 0}\frac{1}{m}\sum_{j,j'}
    \left[D_{0m}^R\hat K_j +D_{0m}^I\hat J_j\right]
    \left[D_{0m}^R\hat K_{j'}+D_{0m}^I\hat J_{j'}\right]
    = -t^2\sum_{m \neq 0}\frac{1}{m}\sum_{j,j'}
    \left[\left(D_{0m}^R\right)^2\hat K_j\hat K_{j'} 
    + \left(D_{0m}^I\right)^2\hat J_j \hat J_{j'} \right]\\
    & = -t^2\left[ D^K \hat K ^ 2 + D^J \hat J ^ 2\right].
\end{aligned}
\end{equation}
In the second equality, the cross terms $\hat K_j \hat J_{j'}$ vanish because, for each $m$, $D_{0m}$ is either purely real or purely imaginary. Here $\hat K = \sum_j \hat K_j$ and $\hat J = \sum_j \hat J_j$ are the total kinetic and current operators, respectively. The quantities $D^K$ and $D^J$ are dimensionless factors defined as
\begin{equation}\label{eq:SW_DK_DJ_def}
    D^K=\sum_{m \neq 0}\frac{\left(D_{0m}^R\right)^2}{m},
    \qquad
    D^J=\sum_{m \neq 0}\frac{\left(D_{0m}^I\right)^2}{m}.
\end{equation}
Using Eq.~\eqref{eq:SW_Peierls_matrix_element_0m}, these factors can be written as
\begin{equation}\label{eq:DKJ}
    D^{K(J)} = e^{-g^2/L}
    \sum_{\mathclap{\substack{m>0 \\ m\,\mathrm{even\,(odd)}}}}
    \frac{(g^2/L)^m}{m(m!)}.
\end{equation}
For weak coupling, $g/\sqrt {L} \ll 1$, the sums are dominated by their lowest-order terms, $m = 2$ for $D^K$ and $m = 1$ for $D^J$, giving
\begin{equation}\label{eq:DKJ_small_g_approx}
    D^K \simeq \frac{g^4}{4L^2}, \qquad D^J \simeq \frac{g^2}{L}.
\end{equation}

Combining the zeroth-, first-, and second-order contributions, the effective Hamiltonian is
\begin{equation}\label{eq:SW_Heff_final}
\begin{aligned}
    \hat H^{\mathrm{eff}}
    & = \omega\, \hat P_0 \hat H'_{\mathrm{rot}} \hat P_0
    = \omega\hat H_{\mathrm{rot}}^{'(0)}
    + \hat H_{\mathrm{rot}}^{'(1)}
    + \frac{1}{\omega} \hat H_{\mathrm{rot}}^{'(2)} \\
    &=
    \hat H^{\mathrm{EHM}}\big|_{\tilde t}
    - \frac{t^2}{\omega}
    \left[
    D^K \hat K^2 + D^J \hat J^2
    \right].
\end{aligned}
\end{equation}

\subsection{Validity of the high-frequency expansion}\label{sec:SW_validity}

The SW transformation relies on the assumption that the block-off-diagonal part of $\hat H_1/\omega$ is small compared with the block-diagonal term $\hat H_0$. The dominant off-diagonal block connects the zero-photon subspace to the two-photon subspace through $\hat K$. Using Eqs.~\eqref{eq:SW_Peierls_matrix_element_0m} and \eqref{eq:SW_H1_def}, this block reads $\hat P_2 (\hat H_1/\omega) \hat P_0 = \omega^{-1} t\, e^{-g^2/2L}\,\bigl(g^2/\sqrt{2}L\bigr)\,\hat K \otimes |2\rangle\langle 0|$, with dimensionless ground-state magnitude
\begin{equation}\label{eq:SW_epsilon_SW}
\epsilon_{\mathrm{SW}} = \frac{t}{\omega}\, e^{-g^2/2L}\, \frac{g^2}{\sqrt{2}L}\, K_0,
\end{equation}
where $K_0 = \langle\hat K\rangle$ is the ground-state expectation value of $\hat K$. The operator $-t\hat K$ is the tight-binding Hamiltonian, whose ground state at fixed particle number is the Fermi sea. Therefore, at half filling, $K_0$ is bounded from above by its Fermi-sea value $K_{\mathrm{FS}}$, obtained by occupying all states with $|p| < k_F = \pi/2$,
\begin{equation}\label{eq:FermiSea_K0}
K_{\mathrm{FS}} = \sum_{\sigma}\sum_{|p|<\pi/2} 2\cos p = 2\cdot\frac{L}{2\pi}\int_{-\pi/2}^{\pi/2} 2\cos p\, dp = \frac{4L}{\pi}.
\end{equation}
Evaluating Eq.~\eqref{eq:SW_epsilon_SW} with $K_0 = K_{\mathrm{FS}}$ gives
\begin{equation}\label{eq:SW_epsilon_SW_FS}
\epsilon_{\mathrm{SW}} = \frac{2\sqrt{2}}{\pi}\frac{t}{\omega}\, g^2 e^{-g^2/2L}.
\end{equation}
Since the level spacing of $\hat H_0$ is $1$, $\epsilon_{\mathrm{SW}}$ directly measures the ratio of the perturbation to the dominant term. As $\epsilon_{\mathrm{SW}}$ increases monotonically with $g$ over the coupling range considered at fixed $\omega$, the accuracy of the high-frequency expansion gradually decreases as the light--matter coupling becomes stronger. We therefore adopt the criterion $\epsilon_{\mathrm{SW}} \leq 0.15$ throughout this work; the condition $\epsilon_{\mathrm{SW}} = 0.15$ defines a maximum coupling $g_{\max}$, beyond which we consider the analysis unreliable. Since $K_{\mathrm{FS}} \geq K_0$, Eq.~\eqref{eq:SW_epsilon_SW_FS} overestimates $\epsilon_{\mathrm{SW}}$ at any given $g$, so the resulting $g_{\max}$ is smaller than that obtained with the exact $K_0$, making this criterion conservative.

\subsection{Mean-field decomposition of the $\hat K^2$ term}

A mean-field (MF) decomposition is performed by writing $\hat K = K_0 + \delta\hat K$, where $\delta\hat K$ is the fluctuation. We then have
\begin{equation}\label{eq:MF_K2}
\hat K^2 = 2K_0\hat K - K_0^2 + \delta\hat K^2 .
\end{equation}
With the fluctuation term $\delta\hat K^2$ neglected and the constant $-K_0^2$ dropped, $2K_0\hat K$ combines with the hopping term of $\hat H^{\mathrm{EHM}}\big|_{\tilde t}$ and yields a new form of effective Hamiltonian in Eq.~\eqref{eq:SW_Heff_final}, namely
\begin{equation}\label{eq:MF_Heff_final}
\hat H^{\mathrm{eff}}_{\mathrm{MF}} \simeq \hat H^{\mathrm{EHM}}\big|_{t_{\mathrm{eff}}}
- \frac{t^2}{\omega} D^J \hat J^2,
\end{equation}
with
\begin{equation}\label{eq:MF_teff}
t_{\mathrm{eff}} = \tilde t + \frac{2t^2K_0D^K}{\omega}.
\end{equation}
In principle, $K_0$ should be determined by the ground state of $\hat H^{\mathrm{eff}}_{\mathrm{MF}}$, which itself depends on $K_0$ through $t_{\mathrm{eff}}$. We avoid this self-consistency problem by setting $K_0 = K_{\mathrm{FS}}$, Eq.~\eqref{eq:FermiSea_K0}, which provides an upper bound on the $\hat K^2$ correction to $t_{\mathrm{eff}}$.

\subsection{Numerical validation of the effective Hamiltonian}

\begin{figure}[t]
\begin{center}
\includegraphics[width=0.5\columnwidth]{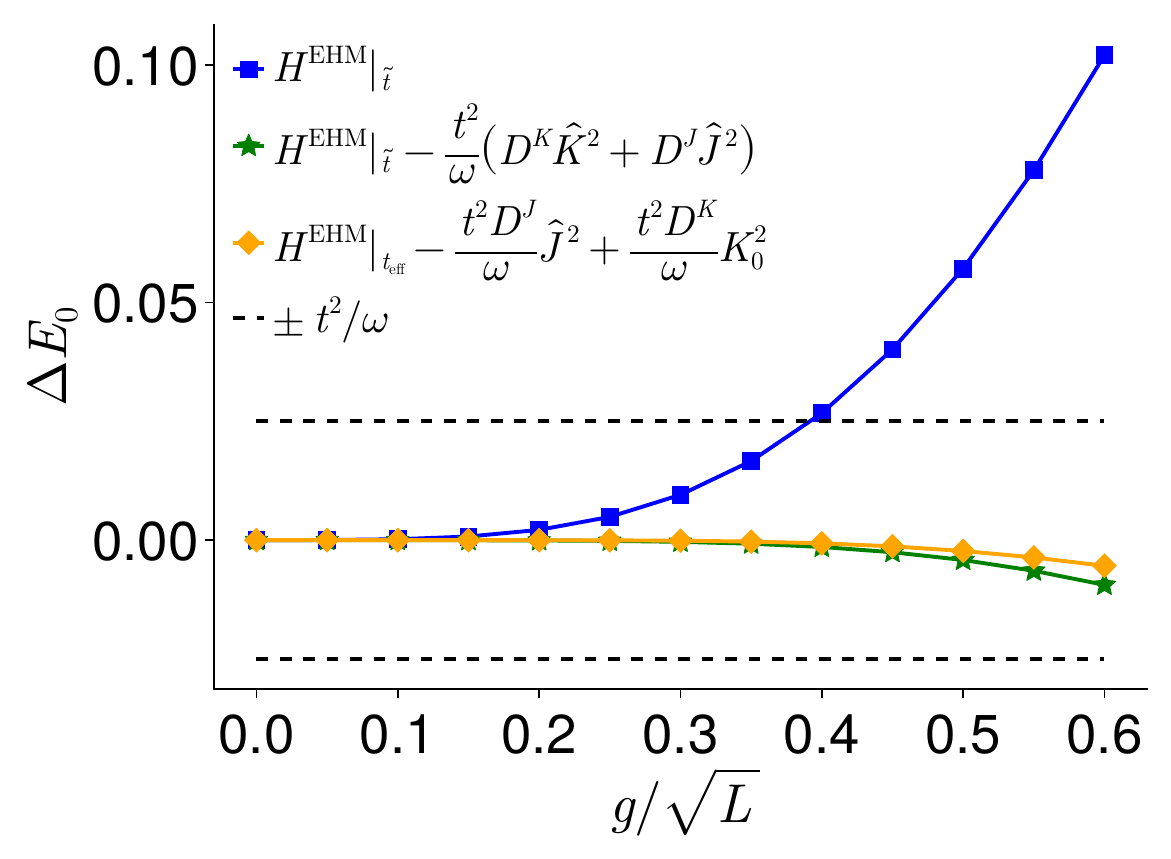}
\end{center}
\caption{\textbf{Numerical validation of the effective Hamiltonians.} Ground-state energy deviations of $\hat H^{\mathrm{EHM}}|_{\tilde t}$, $\hat H^{\mathrm{eff}}$, and $\hat H^{\mathrm{eff}}_{\mathrm{MF}}$ from the full Hamiltonian are shown as a function of the normalized coupling $g/\sqrt{L}$ for $L = 12$, $U = -2.0$, $V = -0.3$, and $\omega = 40$. The deviation is defined as $\Delta E_0 = E_0 - E_0^{\mathrm{full}}$, where $E_0$ is the ground-state energy of each of these Hamiltonians. For $\hat H^{\mathrm{eff}}_{\mathrm{MF}}$, the constant energy shift $t^2D^K K_0^2/\omega$, omitted in Eq.~\eqref{eq:MF_Heff_final}, is restored when comparing ground-state energies. The dashed lines indicate the scale $\pm t^2/\omega$.}
\label{fig:Heff_energy_benchmark}
\end{figure}

As a numerical validation, we compare the ground-state energies obtained from $\hat H^{\mathrm{EHM}}\big|_{\tilde t}$, $\hat H^{\mathrm{eff}}$, and $\hat H^{\mathrm{eff}}_{\mathrm{MF}}$ for a system with $L=12$, $U=-2.0$, $V=-0.3$, and $\omega=40$. All energies are compared with the energy of the full Hamiltonian. Supplementary Figure~\ref{fig:Heff_energy_benchmark} shows the ground-state energy deviations as a function of the light--matter coupling. The deviations obtained from $\hat H^{\mathrm{eff}}$ and $\hat H^{\mathrm{eff}}_{\mathrm{MF}}$ remain within the scale set by $\pm t^2/\omega$ throughout the range shown, whereas the deviation from $\hat H^{\mathrm{EHM}}\big|_{\tilde t}$ is significantly larger. This demonstrates the importance of the $\omega^{-1}$ correction and confirms the accuracy of the effective Hamiltonians. The deviations grow with $g$, consistent with the decreasing accuracy of the high-frequency expansion at stronger light--matter coupling discussed in Sec.~\ref{sec:SW_validity}.

\section{Charge Luttinger parameter from $g$-ology and RG flow}

\subsection{Luttinger model}

The effective Hamiltonian contains the standard extended Hubbard model with the hopping amplitude replaced by $t_\mathrm{eff}$, as shown in Eq.~\eqref{eq:MF_Heff_final}. The low-energy theory of this term follows the standard $g$-ology treatment of the extended Hubbard model. At half filling, with the same $g$-ology convention as in the main text, the scattering couplings are~\cite{tsuchiizu2002prl, tsuchiizu2004prb}
\begin{equation}\label{eq:TLL_g_def}
\begin{aligned}
g_{1\parallel}=g_{3\parallel} &= -2V, \\
g_{2\parallel}=g_{4\parallel} &= +2V, \\
g_{1\perp}=g_{3\perp} &= U-2V, \\
g_{2\perp}=g_{4\perp} &= U+2V .
\end{aligned}
\end{equation}
The standard Luttinger model involves only the forward-scattering terms and can be diagonalized exactly~\cite{Giamarchi, voit1995rpp, miranda2003bjp}. Since the Luttinger Hamiltonian exhibits spin–charge separation, the coupling constants are conveniently written in the charge and spin basis,
\begin{equation}\label{eq:TLL_g24_rhosigma}
\begin{aligned}
g_{2\rho}^{\mathrm{eff}} &= g_{2\parallel}+g_{2\perp}-g_{1\parallel}, \\
g_{4\rho} &= g_{4\parallel}+g_{4\perp}, \\
g_{2\sigma}^{\mathrm{eff}} &= g_{2\parallel}-g_{2\perp}-g_{1\parallel}, \\
g_{4\sigma} &= g_{4\parallel}-g_{4\perp}.
\end{aligned}
\end{equation}
Here $g_{1\parallel}$ enters $g_{2\nu}^{\mathrm{eff}}$ because, after bosonization, the $g_{1\parallel}$ term has the same quadratic form as the $g_{2\parallel}$ term with the opposite sign and is therefore absorbed into the $g_{2\parallel}$ channel~\cite{tsuchiizu2002prl, voit1995rpp, Giamarchi}. The charge and spin Luttinger parameters and velocities are then~\cite{voit1995rpp, Giamarchi, miranda2003bjp}
\begin{align}
K_\nu &=
\left[\frac{2\pi v_F+g_{4\nu}-g_{2\nu}^{\mathrm{eff}}}
{2\pi v_F+g_{4\nu}+g_{2\nu}^{\mathrm{eff}}}\right]^{1/2}, \label{eq:TLL_K_def} \\
v_\nu &=
v_F\left[\left(1+\frac{g_{4\nu}}{2\pi v_F}\right)^2
-\left(\frac{g_{2\nu}^{\mathrm{eff}}}{2\pi v_F}\right)^2\right]^{1/2}, \label{eq:TLL_v_def}
\end{align}
where $\nu=\rho,\sigma$, and $v_F$ is the Fermi velocity. Since the effective nearest-neighbor dispersion is $\epsilon(k)=-2t_{\mathrm{eff}}\cos k$, at half filling one has $k_F=\pi/2$ and therefore $v_F=\partial_k\epsilon(k)|_{k_F}=2t_{\mathrm{eff}}$. Substituting Eqs.~\eqref{eq:TLL_g_def} and \eqref{eq:TLL_g24_rhosigma} yields
\begin{equation}\label{eq:TLL_K_v_explicit}
\begin{aligned}
K_\rho &= \left[\frac{2\pi t_{\mathrm{eff}} - V}{2\pi t_{\mathrm{eff}} + U + 5V}\right]^{1/2}, &
v_\rho &= \frac{1}{\pi}\Big[(2\pi t_{\mathrm{eff}} - V)(2\pi t_{\mathrm{eff}} + U + 5V)\Big]^{1/2}, \\
K_\sigma &= \left[\frac{2\pi t_{\mathrm{eff}} - V}{2\pi t_{\mathrm{eff}} - U + V}\right]^{1/2}, &
v_\sigma &= \frac{1}{\pi}\Big[(2\pi t_{\mathrm{eff}} - V)(2\pi t_{\mathrm{eff}} - U + V)\Big]^{1/2}.
\end{aligned}
\end{equation}

\subsection{Renormalization group (RG) analysis}\label{sec:RG_Analysis}

At half filling, the backscattering and umklapp scattering processes affect the low-energy physics beyond the $g$-ology estimate of $K_\rho$ discussed above. Therefore, the effects of $g_{1\perp}$, $g_{3\parallel}$, and $g_{3\perp}$ must be included through the RG flow. The relevant interaction Hamiltonians take the form~\cite{voit1995rpp, Giamarchi, miranda2003bjp, nakamura1999jpsj}
\begin{equation}\label{eq:RG_nonlinear_terms}
\begin{aligned}
\hat H_{g_{1\perp}} &=
\frac{2g_{1\perp}}{(2\pi\alpha)^2}
\int_0^L dx\;
\cos\!\left(2\sqrt{2\pi}\,\hat\phi_\sigma(x)\right), \\
\hat H_{g_{3\perp}} &=
\frac{2g_{3\perp}}{(2\pi\alpha)^2}
\int_0^L dx\;
\cos\!\left(2\sqrt{2\pi}\,\hat\phi_\rho(x)\right), \\
\hat H_{g_{3\parallel}} &=
\frac{2g_{3\parallel}}{(2\pi\alpha)^2}
\int_0^L dx\;
\cos\!\left(2\sqrt{2\pi}\,\hat\phi_\rho(x)\right)
\cos\!\left(2\sqrt{2\pi}\,\hat\phi_\sigma(x)\right),
\end{aligned}
\end{equation}
where $\hat\phi_\rho$ and $\hat\phi_\sigma$ are the charge and spin boson field operators, introduced in detail in Sec.~\ref{sec:bosonization}, and $\alpha$ is the short-distance cutoff. The singlet superconducting (SS) phase lies in a charge-gapless and spin-gapped regime~\cite{penc1994prb}, corresponding to a Luther--Emery liquid. In this regime, the $g_{1\perp}$ cosine potential is minimized and the spin field is pinned, so that $\langle \cos(2\sqrt{2\pi}\,\hat\phi_\sigma)\rangle = -\operatorname{sgn}(g_{1\perp})$. The $g_{3\parallel}$ term then reduces to the same charge-sector operator as the $g_{3\perp}$ term and can be absorbed into an effective umklapp coupling. Accordingly, the charge-sector RG flow is initialized with
\begin{equation}\label{eq:RG_g3perp_eff}
    g_{3\perp}^{\mathrm{eff}} = g_{3\perp} - \operatorname{sgn}(g_{1\perp}) g_{3\parallel}.
\end{equation}

The RG flow is implemented by progressively reducing the momentum cutoff $\Lambda$ around the Fermi points. We introduce the parameter
\begin{equation}\label{eq:RG_flow_parameter}
    l=\ln\frac{\Lambda_0}{\Lambda},
\end{equation}
where $\Lambda_0$ is the initial cutoff. Equivalently, $\Lambda(l)=\Lambda_0 e^{-l}$. Thus, increasing $l$ corresponds to lowering the cutoff $\Lambda$ and integrating out high-energy modes farther away from the Fermi points. The RG flow equations for the charge and spin sectors follow~\cite{voit1995rpp, Giamarchi}
\begin{equation}\label{eq:RG_flow_differential_eq}
    \frac{dK_\nu}{dl} = -\frac{1}{2}K_\nu^2
    \left( \frac{y_\nu}{\pi v_\nu} \right)^2,  \qquad
    \frac{dy_\nu}{dl} = y_\nu(2-2K_\nu),
\end{equation}
where $y_\rho \equiv g_{3\perp}^{\mathrm{eff}}$ and $y_\sigma \equiv g_{1\perp}$. The solution to Eq.~\eqref{eq:RG_flow_differential_eq} is given by
\begin{equation}\label{eq:RG_flow_solution}
    \left(\frac{y_\nu(l)}{\pi v_\nu}\right)^2
    - \left(\frac{y_{\nu,0}}{\pi v_\nu}\right)^2
    = 8\left[ 
    \ln\frac{K_\nu(l)}{K_{\nu,0}}
    + \frac{1}{K_\nu(l)}
    - \frac{1}{K_{\nu,0}}
    \right].
\end{equation}
If the coupling flows to zero, the corresponding scattering process is irrelevant. If the coupling diverges, we refer to this behavior as a flow to strong coupling, indicating that the scattering process is relevant. In the SS phase, where $g_{3\perp}^{\mathrm{eff}}$ is irrelevant, the renormalized Luttinger parameter $K_\rho^*$ follows from Eq.~\eqref{eq:RG_flow_solution} by setting $y_\rho(l \to \infty) = 0$ and $K_\rho(l \to \infty) = K_\rho^*$. The resulting RG flows for the uncoupled half-filled 1D EHM ($g=0$) are shown in Supplementary Fig.~\ref{fig:RGFlow}.

\begin{figure}[t]
\begin{center}
\includegraphics[width=0.5\columnwidth]{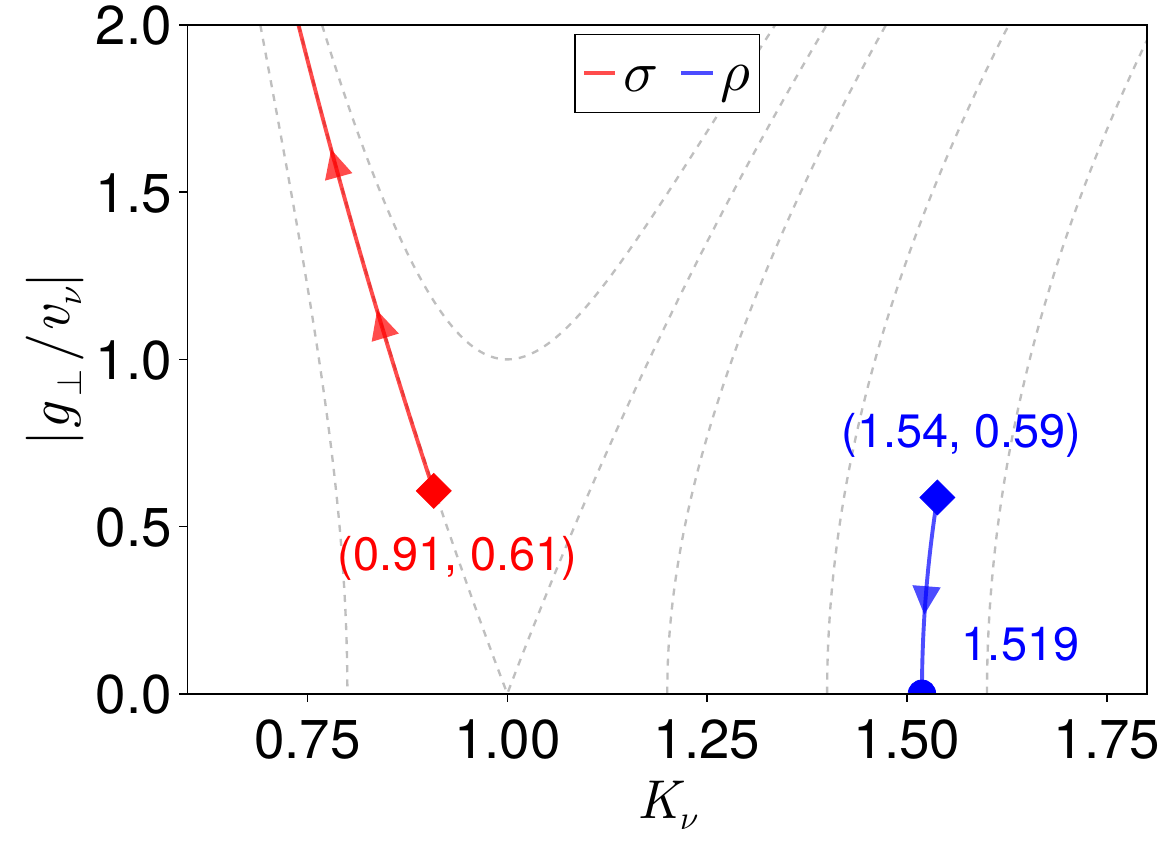}
\end{center}
\caption{\textbf{RG flow diagram.} The RG flow diagram for the spin and charge sectors is shown for the uncoupled half-filled 1D EHM with $U=-2.0$ and $V=-0.3$. The dashed curves represent RG flows from different initial conditions and serve as a guide to the flow structure in parameter space. The spin and charge flows are represented by the red and blue curves, respectively. Diamonds mark the initial points, obtained from Eqs.~\eqref{eq:TLL_g_def},~\eqref{eq:TLL_K_v_explicit}, and~\eqref{eq:RG_g3perp_eff}. In the spin sector, $y_\sigma = g_{1\perp}$ flows toward strong coupling, whereas in the charge sector, $y_\rho = g^{\mathrm{eff}}_{3\perp}$ flows to zero and $K_\rho$ approaches a finite renormalized value.}
\label{fig:RGFlow}
\end{figure}

\section{Bosonization}\label{sec:bosonization}

\subsection{Bosonization framework}

In this section, we summarize the fundamentals of the bosonization framework and follow the conventions of Ref.~\cite{miranda2003bjp}. By linearizing the dispersion around the Fermi points $\pm k_F$, low-energy fermions are separated into left- and right-moving branches. The low-energy excitations are then described in terms of bosonic operators~\cite{miranda2003bjp, Giamarchi}. The fermionic annihilation operator is expressed as 
\begin{equation}
\label{eq:PCorr_psi_annihi_decomposition}
\hat\psi_s(x) \approx e^{ik_F x}\hat\psi_{Rs}(x)+e^{-ik_F x}\hat\psi_{Ls}(x),
\end{equation}
where the right- and left-moving fields are bosonized as
\begin{equation}\label{eq:SI_bosonization_formula}
\hat\psi_{(R,L)s}(x) = \frac{\hat F_{(R,L)s}}{\sqrt{2\pi\alpha}}\, \exp\!\left[{\pm i\frac{2\pi \hat N_{(R,L)s}}{L}x}\right] \, \exp\!\left[-i\sqrt{2\pi}\,\hat\phi_{(R,L)s}(x)\right],
\end{equation}
with $s = \uparrow, \downarrow$. Here we denote the spin index by $s$ to avoid confusion with the spin-sector label $\sigma$ introduced below. The operator $\hat N_{(R,L)s}$ counts the number of right- (left-) moving electrons with spin $s$ measured from the Fermi sea, and $\alpha$ is a short-distance cutoff. The Klein factor $\hat F_{(R,L)s}$ lowers $\hat N_{(R,L)s}$ by one, and $\hat F^\dagger_{(R,L)s}$ raises it by one~\cite{miranda2003bjp}. The bosonic fields $\hat\phi_{(R,L)s}(x)$ are
\begin{equation}\label{eq:SI_chiral_field}
\hat\phi_{(R,L)s}(x) = \frac{i}{\sqrt{L}}\sum_{q>0}\frac{e^{-\alpha q/2}}{\sqrt{q}}
\left[e^{\pm iqx}\hat b^{R,L}_{qs} - e^{\mp iqx}\hat b^{R,L\dagger}_{qs}\right],
\end{equation}
where $\hat b^{R,L}_{qs}$ and its Hermitian conjugate are bosonic operators constructed from the density operators $\hat\rho_{(R,L)s}(q)$ of each branch. For $q>0$,
\begin{equation}\label{eq:SI_boson_def}
\hat b^{R,L\dagger}_{qs} = \sqrt{\frac{2\pi}{Lq}}\,\hat\rho_{(R,L)s}(q), \qquad
\hat b^{R,L}_{qs} = \sqrt{\frac{2\pi}{Lq}}\,\hat\rho_{(R,L)s}(-q).
\end{equation}

For spinful fermion systems, instead of working in the spin basis $s$, it is common to work in the charge--spin basis $\nu = \rho,\sigma$. We next introduce the charge and spin combinations of the bosonic operators,
\begin{equation}\label{eq:SI_b_nu}
\hat b^{R,L}_{q\rho} = \frac{\hat b^{R,L}_{q\uparrow} + \hat b^{R,L}_{q\downarrow}}{\sqrt{2}}, \qquad
\hat b^{R,L}_{q\sigma} = \frac{\hat b^{R,L}_{q\uparrow} - \hat b^{R,L}_{q\downarrow}}{\sqrt{2}},
\end{equation}
which are also bosonic operators. The same linear combinations define the bosonic fields $\hat\phi_{(R,L)\nu}(x)$ and the number operators $\hat N_{(R,L)\nu}$ in the basis $\nu$, 
\begin{equation}\label{eq:SI_fields_nu}
\begin{aligned}
\hat\phi_{(R,L)\rho} &= \frac{\hat\phi_{(R,L)\uparrow} + \hat\phi_{(R,L)\downarrow}}{\sqrt{2}}, \qquad
\hat\phi_{(R,L)\sigma} = \frac{\hat\phi_{(R,L)\uparrow} - \hat\phi_{(R,L)\downarrow}}{\sqrt{2}}, \\
\hat N_{(R,L)\rho} &= \frac{\hat N_{(R,L)\uparrow} + \hat N_{(R,L)\downarrow}}{\sqrt{2}}, \qquad
\hat N_{(R,L)\sigma} = \frac{\hat N_{(R,L)\uparrow} - \hat N_{(R,L)\downarrow}}{\sqrt{2}}.
\end{aligned}
\end{equation}
Consequently, $\hat\phi_{(R,L)\nu}(x)$ takes the form of Eq.~\eqref{eq:SI_chiral_field} with $\hat b^{R,L}_{qs} \to \hat b^{R,L}_{q\nu}$.

For each sector, it is common to define the so-called dual fields
\begin{equation}\label{eq:SI_phi_theta_nu}
\hat\phi_\nu = \frac{\hat\phi_{L\nu} - \hat\phi_{R\nu}}{\sqrt{2}}, \qquad
\hat\theta_\nu = \frac{\hat\phi_{L\nu} + \hat\phi_{R\nu}}{\sqrt{2}},
\end{equation}
together with the zero-mode operators
\begin{equation}\label{eq:SI_zero_modes_nu}
\hat N_\nu = \hat N_{R\nu} + \hat N_{L\nu}, \qquad
\hat J_\nu = \hat N_{R\nu} - \hat N_{L\nu}.
\end{equation}
For the charge sector, $\hat N_\rho$ measures the deviation of the total electron number from the Fermi-sea value and $\hat J_\rho$ the imbalance between right- and left-moving electrons, each rescaled by $1/\sqrt{2}$.

In the Luther--Emery liquid, where the umklapp coupling flows to zero (see Sec.~\ref{sec:RG_Analysis}), the charge sector of the EHM is described by the Luttinger Hamiltonian $\hat H_\rho = \hat H_{b\rho} + \hat H_{N\rho}$~\cite{Giamarchi, miranda2003bjp}, with
\begin{align}
\hat H_{b\rho} &= v_S\sum_{q > 0} q\left(\hat d^{1\dagger}_{q\rho}\hat d^{1}_{q\rho} + \hat d^{2\dagger}_{q\rho}\hat d^{2}_{q\rho}\right), \nonumber \\
\hat H_{N\rho} &= \frac{\pi}{2L}\left[v_N\hat N_\rho^2 + v_J \hat J_\rho^2\right]. \label{eq:SI_HTLL}
\end{align}
Here, $\hat H_{b\rho}$ and $\hat H_{N\rho}$ describe the nonzero-momentum excitations and the zero-momentum sector, respectively. The operators $\hat d^{1}_{q\rho}$ and $\hat d^{2}_{q\rho}$ are the Bogoliubov-transformed bosons. For each sector $\nu$, these boson operators are defined by
\begin{equation}\label{eq:SI_Bogoliubov}
\hat d^1_{q\nu} = \cosh\gamma_\nu\,\hat b^R_{q\nu} + \sinh\gamma_\nu\,\hat b^{L\dagger}_{q\nu}, \qquad
\hat d^{2\dagger}_{q\nu} = \sinh\gamma_\nu\,\hat b^R_{q\nu} + \cosh\gamma_\nu\,\hat b^{L\dagger}_{q\nu},
\end{equation}
with $\gamma_\nu = -\frac{1}{2}\ln K_\nu$, through which $K_\rho^*$ enters $\hat H_{b\rho}$. The sound, density, and current velocities are given by $v_S = v_\rho$, $v_N = v_\rho/K_\rho^*$, and $v_J = v_\rho K_\rho^*$. The three velocities of the conventional Luttinger Hamiltonian therefore satisfy the velocity relation $v_S^2 = v_N v_J$~\cite{Giamarchi, miranda2003bjp, nguyen2026arxiv}. Physically, $v_S$ is the propagation velocity of the collective charge excitations described by $\hat d^{1}_{q\rho}$ and $\hat d^{2}_{q\rho}$, while $v_N$ and $v_J$ set the energy cost of adding particles and of creating an imbalance between right- and left-moving particles, respectively.

\subsection{Singlet pairing correlation in the continuum limit}

A central prediction of Luttinger-liquid theory is that correlation functions exhibit power-law decay, with exponents determined by the Luttinger parameters. Therefore, the singlet pairing correlation provides an independent way to estimate $K_\rho$. However, the Luttinger-liquid description is formulated in terms of continuum field operators, whereas our numerical calculation is performed on a finite-size lattice system. To connect these two descriptions, we first derive the second-quantized lattice expression for the singlet pairing correlation from the continuum field operators.

The continuum fermionic field operator $\hat\psi_s(x)$ annihilates a fermion with spin $s$ at position $x$. Analogously, on the lattice, the continuum field operator is related to the lattice annihilation operator by $\hat c_{js}\simeq \hat\psi_s(x_j)$, where $x_j = j$, with the lattice constant set to unity. Therefore,
\begin{equation}
\label{eq:PCorr_lattice_field_decomposition}
\hat c_{js}\simeq e^{ik_F x_j}\hat\psi_{Rs}(x_j)+e^{-ik_F x_j}\hat\psi_{Ls}(x_j).
\end{equation}
Thus,
\begin{equation}
\label{eq:PCorr_lattice_field_decomposition_p1}
\begin{aligned}
\hat c_{j+1,s} &\simeq e^{ik_F}e^{ik_F x_j}\hat\psi_{Rs}(x_{j+1})+e^{-ik_F}e^{-ik_F x_j}\hat\psi_{Ls}(x_{j+1}) \\
&\simeq e^{ik_F}e^{ik_F x_j}\hat\psi_{Rs}(x_j)+e^{-ik_F}e^{-ik_F x_j}\hat\psi_{Ls}(x_j).
\end{aligned}
\end{equation}
The approximation $\hat\psi_{Rs}(x_{j+1})\simeq\hat\psi_{Rs}(x_j)$ is made because of the long-wavelength approximation, and similarly for the left-moving field. At half filling, $k_F=\pi/2$. Combining Eqs.~\eqref{eq:PCorr_lattice_field_decomposition} and~\eqref{eq:PCorr_lattice_field_decomposition_p1}, the continuum field operators can be expressed in terms of the second-quantized lattice operators as
\begin{equation}
\label{eq:PCorr_field_op_in_c}
\hat\psi_{Rs}(x_j)\simeq \frac{e^{-ik_F x_j}}{2}\left(\hat c_{js}-i \hat c_{j+1,s}\right), \qquad
\hat\psi_{Ls}(x_j)\simeq \frac{e^{ik_F x_j}}{2}\left(\hat c_{js}+i \hat c_{j+1,s}\right).
\end{equation}
The phase factors in Eq.~\eqref{eq:PCorr_field_op_in_c} cancel in the singlet pairing channel. Therefore, the singlet pairing creation operator $\hat O^\dagger_{\mathrm{SS}}(x_j)$ can be expressed as
\begin{equation}
\label{eq:PCorr_singlet_pairing_operator_second_quantized}
\begin{aligned}
\hat O^\dagger_{\mathrm{SS}}(x_j)
&= \hat\psi_{R\uparrow}^\dagger(x_j)\hat\psi_{L\downarrow}^\dagger(x_j)
+\hat\psi_{L\uparrow}^\dagger(x_j)\hat\psi_{R\downarrow}^\dagger(x_j) \\
&= \frac{1}{4}
\left(\hat c_{j\uparrow}^\dagger + i\hat c_{j+1,\uparrow}^\dagger\right)
\left(\hat c_{j\downarrow}^\dagger - i\hat c_{j+1,\downarrow}^\dagger\right)
+\frac{1}{4}
\left(\hat c_{j\uparrow}^\dagger - i\hat c_{j+1,\uparrow}^\dagger\right)
\left(\hat c_{j\downarrow}^\dagger + i\hat c_{j+1,\downarrow}^\dagger\right)\\
&= \frac{1}{2}
\left(\hat c_{j\uparrow}^\dagger \hat c_{j\downarrow}^\dagger
+\hat c_{j+1,\uparrow}^\dagger \hat c_{j+1,\downarrow}^\dagger\right) 
= \frac{1}{2}\left(\hat\Delta_j^\dagger+\hat\Delta_{j+1}^\dagger\right),
\end{aligned}
\end{equation}
where $\hat\Delta_j^\dagger=\hat c_{j\uparrow}^\dagger \hat c_{j\downarrow}^\dagger$ is the on-site electron pair creation operator. Therefore, the singlet pairing correlation is expressed as
\begin{equation}
\label{eq:PCorr_OSS_correlation_in_Delta}
\begin{aligned}
\left\langle \hat O^\dagger_{\mathrm{SS}}(x_m)\hat O_{\mathrm{SS}}(x_n)\right\rangle
&= \frac{1}{4}\left\langle
\left(\hat\Delta_m^\dagger+\hat\Delta_{m+1}^\dagger\right)
\left(\hat\Delta_n+\hat\Delta_{n+1}\right)
\right\rangle \\
&= \frac{1}{4}\left(
\left\langle \hat\Delta_m^\dagger\hat\Delta_n\right\rangle
+\left\langle \hat\Delta_m^\dagger\hat\Delta_{n+1}\right\rangle
+\left\langle \hat\Delta_{m+1}^\dagger\hat\Delta_n\right\rangle
+\left\langle \hat\Delta_{m+1}^\dagger\hat\Delta_{n+1}\right\rangle
\right).
\end{aligned}
\end{equation}

\subsection{Decay exponent of the singlet pairing correlation}

As defined in Eq.~\eqref{eq:PCorr_singlet_pairing_operator_second_quantized}, $\hat O^\dagger_{\mathrm{SS}}(x) = \hat\psi^\dagger_{R\uparrow}\hat\psi^\dagger_{L\downarrow} + \hat\psi^\dagger_{L\uparrow}\hat\psi^\dagger_{R\downarrow}$. Using Eq.~\eqref{eq:SI_bosonization_formula} and rewriting the fields and number operators in the charge--spin basis with Eqs.~\eqref{eq:SI_fields_nu}, \eqref{eq:SI_phi_theta_nu}, and \eqref{eq:SI_zero_modes_nu}, one obtains~\cite{Giamarchi, miranda2003bjp}
\begin{equation}\label{eq:SI_OSS_bosonized}
\hat O^\dagger_{\mathrm{SS}}(x) = \frac{1}{\pi\alpha}\, e^{-i\sqrt{2}\pi\hat J_\rho x/L}\, e^{i\sqrt{2\pi}\hat\theta_\rho(x)} \cos\!\left(\sqrt{2}\pi\hat N_\sigma \frac{x}{L} + \sqrt{2\pi}\hat\phi_\sigma(x)\right).
\end{equation}

The singlet pairing correlation then takes the general form
\begin{equation}
\label{eq:PCorr_OSS_correlation_general}
C_{\mathrm{SS}}(r) \equiv \left\langle \hat O^\dagger_{\mathrm{SS}}(0)\,\hat O_{\mathrm{SS}}(r)\right\rangle \sim r^{-\eta_{\mathrm{SS}}}.
\end{equation}
Substituting Eq.~\eqref{eq:SI_OSS_bosonized} and its Hermitian conjugate, and using the separation of the charge and spin sectors, the correlation factorizes as
\begin{equation}
\label{eq:PCorr_OSS_correlation_fields}
C_{\mathrm{SS}}(r) = \frac{1}{(\pi\alpha)^2}
\left\langle e^{i\sqrt{2}\pi\hat J_\rho r/L}\right\rangle
\left\langle e^{-i\sqrt{2\pi}\left[\hat\theta_\rho(r)-\hat\theta_\rho(0)\right]}\right\rangle
\left\langle \cos\!\left(\sqrt{2\pi}\hat\phi_\sigma(0)\right)\cos\!\left(\sqrt{2}\pi\hat N_\sigma\frac{r}{L} + \sqrt{2\pi}\hat\phi_\sigma(r)\right)\right\rangle .
\end{equation}
For a gapless spinful Luttinger liquid, the charge factor decays as $r^{-1/K_\rho}$ and the spin factor as $r^{-K_\sigma}$, giving~\cite{voit1995rpp, Giamarchi}
\begin{equation}
\label{eq:singlet_pairing_decay_general}
\eta_{\mathrm{SS}} = K_\sigma + K_\rho^{-1}.
\end{equation}
In the Luther--Emery liquid, however, the spin field $\hat\phi_\sigma$ is pinned,
so the spin factor in Eq.~\eqref{eq:PCorr_OSS_correlation_fields} reduces to a
constant. Since the spin sector no longer contributes to the power-law decay, the
decay exponent is determined by the charge sector alone,
\begin{equation}
  \eta_{\rm SS} = K_\rho^{-1}.
\end{equation}

On the finite periodic chain, $r$ is replaced by the conformal distance $d(r|L)$ of Eq.~(3) of the main text. This relation allows $K_\rho$ to be extracted by fitting the long-distance behavior of $C_{\mathrm{SS}}(r)$. The fitting procedure is described in the Methods section of the main text.

\subsection{Current--current interaction}

In this subsection, we show that the current--current term in Eq.~\eqref{eq:MF_Heff_final} reduces to a zero-mode term of the charge sector. Since the charge and spin sectors are obtained from the low-energy modes near the two Fermi points, we rewrite the current operator in momentum space using the Fourier transform
\begin{equation}\label{eq:TLL_FourierTrans}
\hat c_{js} = \frac{1}{\sqrt{L}} \sum_p e^{ipj} \hat c_{ps}, \qquad \hat c^\dagger_{js} = \frac{1}{\sqrt{L}} \sum_p e^{-ipj} \hat c^\dagger_{ps}.
\end{equation}
The hopping term then becomes diagonal in momentum,
\begin{equation}
\sum_{j,s}\hat c^\dagger_{js}\hat c_{j+1,s} = \frac{1}{L}\sum_{j,s}\sum_{p,p'} e^{-ipj}e^{ip'(j+1)}\, \hat c^\dagger_{ps}\hat c_{p's} = \sum_{p,s} e^{ip}\, \hat n_{p,s},
\end{equation}
where $\hat n_{p,s} = \hat c^\dagger_{ps}\hat c_{ps}$ denotes the occupation of the momentum mode $p$ with spin $s$. Using Eq.~\eqref{eq:SW_KJ_def}, the current operator reads
\begin{equation}
\hat J = -\sum_{p,s} 2\sin p\, \hat n_{p,s}.
\end{equation}
Writing $\hat n_{p,s} = :\hat n_{p,s}: + \langle\hat n_{p,s}\rangle_{\mathrm{FS}}$, where $:\cdots:$ denotes normal ordering with respect to the Fermi sea, the current splits into a Fermi-sea contribution, $-\sum_{p,s}2\sin p\,\langle\hat n_{p,s}\rangle_{\mathrm{FS}}$, and a normal-ordered part. The Fermi-sea contribution vanishes, since $\sin p$ is odd while the Fermi-sea occupation is symmetric under $p \to -p$. For low-energy states, the normal-ordered occupation $:\hat n_{p,s}:$ is nonzero only near the two Fermi points, so we restrict the momentum sum to the regions $|p - k_F| < \Lambda$ and $|p + k_F| < \Lambda$, where $\Lambda$ is the momentum cutoff. At half filling, $k_F = \pi/2$, so that $\sin p \simeq +1$ near $+k_F$ and $\sin p \simeq -1$ near $-k_F$. The current operator therefore becomes
\begin{equation}
\hat J \simeq -2\sum_s\left[\sum_{|p - k_F| < \Lambda} :\hat n_{p,s}: - \sum_{|p + k_F| < \Lambda} :\hat n_{p,s}:\right].
\end{equation}
The two sums count the right- and left-moving electrons measured from the Fermi sea, i.e., the number operators $\hat N_{(R,L)s}$, so that
\begin{equation}\label{eq:J_zero_mode}
\hat J \simeq -2\sum_s\left(\hat N_{Rs} - \hat N_{Ls}\right) = -2\sqrt{2}\,\hat J_\rho,
\end{equation}
where $\hat J_\rho$ is defined in Eq.~\eqref{eq:SI_zero_modes_nu}. Consequently, $\hat J^2 = 8\hat J_\rho^2$, and the current--current term in Eq.~\eqref{eq:MF_Heff_final} becomes
\begin{equation}\label{eq:JJ_zero_mode}
-\frac{t^2}{\omega} D^J \hat J^2 \simeq -\frac{8t^2D^J}{\omega}\hat J_\rho^2.
\end{equation}
This term adds directly to the zero-mode term in Eq.~\eqref{eq:SI_HTLL}, yielding a reduced effective current velocity 
\begin{equation}\label{eq:vJ}
\tilde v_J = v_J - \frac{16Lt^2D^J}{\pi\omega}.
\end{equation}
The current velocity $v_J$ is positive in the Luttinger model, and its reduced value $\tilde v_J$ should remain positive so that the ground state remains at $J_\rho = 0$. At weak coupling, to the lowest order, $D^J \simeq g^2/L$, and this condition becomes
\begin{equation}\label{eq:SI_vJ_positive}
\frac{g^2}{\omega} < \frac{\pi v_J}{16t^2}.
\end{equation}
This condition thus exhibits the same $g^2/\omega$ scaling as Eq.~\eqref{eq:SW_epsilon_SW_FS}, the validity criterion of the SW transformation. For our parameters, $v_J = v_\rho K_\rho^* \approx 2.07\,t$, so that Eq.~\eqref{eq:SI_vJ_positive} gives $g^2/\omega \lesssim 0.41$, which is automatically satisfied when the criterion $\epsilon_{\mathrm{SW}} \leq 0.15$ of Eq.~\eqref{eq:SW_epsilon_SW_FS} is imposed, giving $g^2/\omega \lesssim 0.17$.

The reduced current velocity $\tilde v_J$ violates the conventional Luttinger-liquid velocity relation, giving $v_S^2 \neq v_N \tilde v_J$. The current velocity $v_J$ is also the charge stiffness of the Luttinger liquid, given by the curvature of the ground-state energy with respect to a threaded flux~\cite{Giamarchi, seidel2005prb}. When a weak magnetic flux $\Phi$ threads a one-dimensional ring, the induced persistent current is proportional to $v_J\Phi/L$~\cite{Giamarchi, seidel2005prb, schmeltzer2001prb}. Coupling to a cavity replaces $v_J$ by $\tilde v_J$ and thus reduces the persistent current at fixed flux.

Although the current--current term modifies the zero-mode sector, it leaves the decay exponent $1/K_\rho^*$ of the SS pairing correlation unchanged. One can show that $\hat J_\rho$ commutes with the Luttinger Hamiltonian~\eqref{eq:SI_HTLL}, so the ground state carries a definite eigenvalue of $\hat J_\rho$. For $\tilde v_J>0$, the zero-mode energy $(\pi/2L)\,\tilde v_J J_\rho^2$ is minimized at $J_\rho=0$, so the ground state lies in the $J_\rho=0$ sector. Therefore, the factor $\langle e^{i\sqrt{2}\pi\hat J_\rho r/L}\rangle$ in Eq.~\eqref{eq:PCorr_OSS_correlation_fields} reduces to unity. The decay is thus governed by the fluctuations of $\hat\theta_\rho$, which contains only nonzero-momentum modes and is controlled by $\hat H_{b\rho}$ alone. Since the current--current term modifies only $\hat H_{N\rho}$ and not $\hat H_{b\rho}$, it does not further modify $K^*_\rho$.